\documentclass[11pt]{article}
\usepackage{graphicx}

\usepackage[top=1.2in, bottom=1.2in, left=1.2in, right=1.2in]{geometry}
\usepackage[qm]{qcircuit}

\usepackage{hyperref}
\hypersetup{
  colorlinks   = true, 
  urlcolor     = blue, 
  linkcolor    = blue, 
  citecolor   = red 
}

\usepackage{amssymb,amsmath,url,amsbsy,etoolbox,multirow,multicol,enumerate}
\usepackage{graphicx,epstopdf,epsfig}
\usepackage{tikz-cd} 
\usepackage{inputenc}
\usepackage{amsmath, mathrsfs,  amssymb,amsbsy,amsfonts,amsthm,latexsym,amsopn,amstext, amsxtra,euscript,amscd}
\usepackage{bbm}
\usepackage{physics}

\usepackage{makecell}
\usepackage{mathtools}
\usepackage{amsthm}
\usepackage{amsmath}
\usepackage{amssymb}
\usepackage{tikz}

\usetikzlibrary{arrows}

\newtheorem{theo}{Theorem}
\newtheorem{prop}[theo]{Proposition}
\newtheorem{cor}[theo]{Corollary}
\newtheorem{lem}[theo]{Lemma}
\theoremstyle{definition}

\newtheorem{exa}[theo]{Example}

\newtheorem{rem}[theo]{Remark}

\numberwithin{theo}{section}

\newcommand{\rmv}[1]{}

\newcommand{\U}{{\mathbb U}}
\newcommand{\F}{{\mathbb F}}

\newcommand{\Z}{{\mathbb Z}}

\newcommand{\cA}{{\mathcal A}}

\newcommand{\cC}{{\mathcal C}}

\newcommand{\cP}{{\mathcal P}}

\newcommand{\ba}{{\mathbf a}}
\newcommand{\bb}{{\mathbf b}}
\newcommand{\bc}{{\mathbf c}}
\newcommand{\bd}{{\mathbf d}}
\newcommand{\be}{{\mathbf e}}

\newcommand{\bu}{{\mathbf u}}
\newcommand{\bv}{{\mathbf v}}

\newcommand{\bx}{{\mathbf x}}
\newcommand{\by}{{\mathbf y}}

\newcommand{\sfZ}{{\sf Z}}

\newcommand{\Tof}{{\sf Tof}}

\renewcommand{\b}{\beta}
\AtBeginDocument{\renewcommand{\d}{\delta}}
\def\a{\alpha}

\def\g{\gamma}

\def\s{\sigma}

\renewcommand{\Res}{{\mathrm{\sf  Res}}}

\newcommand{\sfC}{{\mathrm{\sf C}}}

\renewcommand{\sup}{{\sf supp}}
\renewcommand{\dim}{{\sf dim}}

\newcommand{\rs}{{\sf rs}}
\newcommand{\sq}{{\sf sq}}

\renewcommand{\deg}{\mbox{\sf deg}}

\newcommand{\group}[1]{\mbox{$\langle{#1}\rangle$}}

\newcommand{\inners}[2]{\mbox{$\langle{\,{#1}\,}|\,{#2}\,\rangle_{\sf s}$}}
\newcommand{\ov}[1]{\mbox{$\overline{#1}$}}

\def\matrix#1{\begin{bmatrix}#1\end{bmatrix}} 

\newcounter{alp}
\newcounter{ara}
\newcounter{rom}

\newenvironment{alphalist}{\begin{list}{(\alph{alp})\hfill}{\usecounter{alp}
     \topsep0.4ex \labelwidth.6cm \leftmargin.6cm \labelsep0cm
     \rightmargin0cm \parsep0ex \itemsep0ex}}{\end{list}}
\newenvironment{arabiclist}{\begin{list}{(\arabic{ara})\hfill}{\usecounter{ara}
     \topsep0.4ex \labelwidth.6cm \leftmargin.6cm \labelsep0cm
     \rightmargin0cm \parsep0ex \itemsep0ex}}{\end{list}}

\newif\ifcomment
\commenttrue

\title{Climbing the Clifford Hierarchy II}
\date{\today} 

\newcommand*\samethanks[1][\value{footnote}]{\footnotemark[#1]}
\author{
Akash Bhople\thanks{University of South Florida, Tampa, FL 33620. e-mails:\{akashbhople, tpllaha, diego132\} @usf.edu.}
\and Tefjol Pllaha\samethanks[1]\,\,\,\thanks{Corresponding Author}
\and Diego Romero\samethanks[1]
}

\begin{document}
\maketitle
\begin{abstract}
The Clifford hierarchy plays a fundamental role in fault-tolerant quantum computation, yet its structure beyond the first few levels remains only partially understood. 
This paper significantly extends the framework of Bastioni \textit{et~al.}~\cite{bastioni2026climbingcliffordhierarchy} by investigating successive square roots and controlled operations as mechanisms for constructing gates in higher levels.
For a Hermitian gate $U$, the gate $\sq_m(U) = {\sf exp}(i\pi U/2^{m+1})$ generalizes the square root operation $\widehat{U} = \sq_1(U)$ considered in the earlier work.
Sufficient conditions for hierarchy membership are established for successive square roots of Hermitian Clifford gates, together with bounds involving the residue space of their associated symplectic transformations.
For Hermitian diagonal gates, an integer-valued representation of Boolean phase polynomials yields an exact characterization of the hierarchy levels attained by successive square roots, including bounds and attainability results. 
The interaction between successive square roots and controlled operations is also investigated. Beyond Clifford gates, controlled third-level permutation gates are studied, with exact-level results for certain staircase permutations reaching the fifth and sixth levels.
Finally, a group-theoretic approach based on finite 2-groups and nilpotency establishes that every triangular permutation, and hence its controlled version, belongs to a finite level of the Clifford hierarchy.
\end{abstract}
\section{Introduction}
The Clifford hierarchy consists of infinitely many levels $\cC^{(1)}\subset \cC^{(2)}\subset\cdots$ where the first level is the Pauli group and the $k$th level consists of those gates that conjugate a Pauli gate into the $(k-1)$st level.
The hierarchy was introduced in~\cite{Gottesman-nature99}, and essentially captures those gates that can be implemented fault-tolerantly via the gate teleportation model.
The second level is the Clifford group, whose gates admit efficient classical~\cite{AG04stabilziersimulation} simulation but are insufficient for universal quantum computation.
Non-Clifford gates, often chosen from the third level, are sufficient for universal computation and also supply additional resources for fault-tolerant quantum computation.
Despite significant progress, both in earlier investigations of the hierarchy
\cite{ZXI08,Beigi-qic10,CGK17,PRTC20} and in recent work
\cite{xu2026controlledjumpcliffordhierarchy,bastioni2026climbingcliffordhierarchy,HRT25,Anderson2024, anderson2026affine,WangZhang2026, MarcusSubramanianDallAgnol2026,Aftab2026,QiSarkar2026,DeSilvaLautsch2026},
the structure of its higher levels remains only partially understood.
In contrast, diagonal gates admit a complete characterization~\cite{CGK17}, making them a natural starting point for understanding the full hierarchy.

Two natural operations for constructing higher level gates are taking square roots and introducing controls.
Both are well-understood for diagonal gates~\cite{CGK17,HLCclimbing}, whereas their behavior for non-diagonal gates is more subtle.
The recent work~\cite{bastioni2026climbingcliffordhierarchy}, considered square roots of Hermitian gates $U$ given by $\widehat{U} = {\sf exp}(\pm i\pi U/4) = (I \pm iU)/\sqrt{2}$.
The work characterized Hermitian Clifford gates whose square roots belong to the third level and studied constructions combining square roots and controls to reach the fourth level. It also showed that taking a square root of a non-diagonal Hermitian gate need not preserve membership in the Clifford hierarchy.

The present paper significantly extends that framework in two complementary directions: successive square roots and controlled gates beyond the Clifford group.
For a Hermitian gate $U$ and integer $m\geq 1$, define
\begin{equation*}
\sq_m(U) = {\sf exp}\left(\frac{i\pi}{2^{m+1}}U\right) = {\sf cos}\left(\frac{\pi}{2^{m+1}}\right)I
+i{\sf sin}\left(\frac{\pi}{2^{m+1}}\right)U.
\end{equation*}
In particular $\sq(U) = \sq_1(U) = \widehat{U}$ recovers the operation of~\cite{bastioni2026climbingcliffordhierarchy}, while $[\sq_m(U)]^2 = \sq_{m-1}(U)$.
Thus the construction successively halves the rotation angle. The central question is whether $\sq_m(U)$ belongs to a finite level of the hierarchy and, when it does, how its exact level depends on $m$ and the structure of $U$.
Beyond their relevance to the Clifford hierarchy, such rotations are the building blocks of the Trotter-Suzuki approximation~\cite{trotter1959product,suzuki1976generalized} and play a central role in quantum simulation~\cite{whitfield2011simulation,daley2022practical,li2022paulihedral}.

Successive square roots exhibit behavior that is not captured by a simple one-level-at-a-time rule. The resulting hierarchy level can depend both on the symplectic geometry of a Clifford gate and on the arithmetic structure of the phase polynomial of a diagonal gate. Building on the Pauli and symplectic descriptions of Clifford operators~\cite{PRTC20,bastioni2026climbingcliffordhierarchy}, the present analysis obtains hierarchy bounds for successive roots of Hermitian Clifford gates and exact-level formulas for broad classes of Hermitian diagonal gates. The latter formulas use integer-valued representations of Boolean phase polynomials and their 2-adic coefficients. They also clarify how successive square roots interact with additional controls.

A second major direction concerns controlled third-level gates. 
Recent work has characterized third-level permutation gates in staircase form~\cite{HRT25}, while related results investigate how controlled operations change hierarchy membership~\cite{anderson2025controlledgatescliffordhierarchy,xu2026controlledjumpcliffordhierarchy}. 
Building on these developments, the present paper studies controlled staircase permutations, derives hierarchy-level bounds, and investigates exact-level statements under additional structural assumptions. A separate group-theoretic argument shows that every triangular permutation, as well as its controlled version, belongs to some finite level of the Clifford hierarchy. The argument uses finite 2-groups and nilpotency~\cite{DummitFoote2004}, providing a general existence result that does not require explicit Pauli-conjugation calculations.

The main contributions can be summarized as follows:
\begin{arabiclist}
\item \textbf{Successive square roots of Hermitian Clifford gates.} First, for every Hermitian Clifford gate $C$ satisfying some necessary conditions, we show in Theorem~\ref{T-main-cliff} that $\sq(C)$ is a fourth level gate.
Under the same necessary conditions, we determine the exact level of $\sq_m(C)$; see Theorem~\ref{T-cliff-sq} and Corollary~\ref{C-sqmCliff}.
\item \textbf{Exact levels from phase polynomials.} An integer-valued polynomial representation determines the exact hierarchy level of successive roots of Hermitian diagonal gates and gives explicit bounds and attainability results when sufficiently many qubits are allowed; see Theorem~\ref{T-sqmCliff}.
\item \textbf{Combining roots with controls.} We determine the behavior of introducing multiple controls before or after successive square roots; see Proposition~\ref{P-sq-control} and Proposition~\ref{P-sq-control1}.
\item \textbf{Controlled permutation gates.} Controlled third-level staircase permutations are analyzed, and finite hierarchy membership is established for all triangular permutations through a nilpotency argument.
\end{arabiclist}

Taken together, these results advance the analysis of~\cite{bastioni2026climbingcliffordhierarchy} from a single square root to an entire sequence of square roots, from selected upper bounds to exact levels for important classes of gates, and from controlled Clifford constructions to controlled third-level permutations and general triangular gates. 

The remainder of the paper is organized as follows. Section~\ref{Section2} recalls the necessary definitions and structural properties of the Clifford hierarchy. Section~\ref{Section3} investigates successive square roots of Hermitian Clifford gates. Section~\ref{Section4} derives exact levels using phase polynomials and studies the interaction between successive roots and controlled operations. Section~\ref{Section5} examines controlled third-level permutations and establishes a general hierarchy-membership result using finite nilpotent groups. The paper ends in Section~\ref{Section6}, where we list some conclusions and future directions.

\section{Preliminaries}\label{Section2}
{\bf Pauli gates} consist of the identity gate $I_2$, the bit-flip gate $X$, the phase-flip gate $Z$, and the bit-phase-flip gate $Y = iXZ$. Namely,
\begin{equation*}
I_2 = \matrix{1&0\\0&1},\, X = \matrix{0&1\\1&0},\,Z = \matrix{1&0\\0&-1}, \, Y = \matrix{0&-i\\i&0}. 
\end{equation*}
The {\bf Pauli group on $1$ qubit} is the multiplicative group generated by the Pauli gates.
Namely,
\begin{equation*}
\cP_1 = \{\pm I_2,\pm iI_2, \pm X, \pm iX, \pm Z, \pm iZ,\pm Y,\pm iY\}.
\end{equation*}
Note that a Pauli gate $P\in \cP_1$ is of the form
\begin{equation*}
P = i^cX^aZ^b, \quad a,b\in \F_2, c\in \Z_4.
\end{equation*}
Thus, we may denote a Pauli gate as $P(a,b;c)$. If $c=0$, the Pauli gate will be denoted $P(a,b)$.
The {\bf Pauli group on $n$ qubits} is defined as $\cP_n = \cP_1^{\otimes n}$. That is, $P\in \cP_n$ is of the form $P = P_1\otimes P_2\otimes \cdots \otimes P_n$ where $P_j\in \cP_1$. If we write $P_j = P(a_j,b_j;c_j) = i^{c_j}X^{a_j}Z^{b_j}$, we have that
\begin{align*}
P & = P_1\otimes P_2\otimes \cdots \otimes P_n\\
& = i^{c_1}X^{a_1}Z^{b_1}\otimes i^{c_2}X^{a_2}Z^{b_2}\otimes \cdots \otimes i^{c_n}X^{a_n}Z^{b_n}\\
& = i^{c_1+\cdots+c_n}(X^{a_1}\otimes X^{a_2}\otimes \cdots \otimes X^{a_n})(Z^{b_1}\otimes Z^{b_2}\otimes \cdots \otimes Z^{b_n})\\
&\equiv P(\ba,\bb;c)
\end{align*}
where $\ba = (a_1,a_2,\ldots,a_n), \bb = (b_1,b_2,\ldots,b_n)\in \F_2^n$, $c = c_1+c_2+\cdots+c_n\in \Z_4$.
We will abuse notation and call $P\in \cP_n$ a Pauli gate as well.
Note that $E = P(\ba,\bb;c)\in \cP_n$ is Hermitian if and only if $c = \ba\bb^\top\pmod2$. 
We will use this notation to distinguish between generic Pauli gates that satisfy $P^2 = \pm I$ and Hermitian Pauli gates that satisfy $E^2 = I$.


The {\bf Clifford hierarchy on $n$ qubits} is defined as a union of infinitely many levels
\begin{equation*}
\cC_n = \bigcup_{k = 1}^\infty \cC_n^{(k)},
\end{equation*}
where the first level is the Pauli group, that is, $\cC^{(1)}_n = \cP_n$ and higher levels are defined as $\cC_n^{(k)} = \{U\in \mathbb{U}(2^n)\mid U\cP_nU^\dagger \subset \cC_n^{(k-1)}\}.$ 
We will drop the subscript $n$ when it is irrelevant or clear from the context.
The second level $\cC^{(2)}_n$ is called the {\bf Clifford group on $n$ qubits}.
We will refer to a gate from the second level as a {\bf Clifford gate}. 
Let us denote
\begin{equation*}
S = \matrix{1&0\\0&i} \text{ and } H = \frac{1}{\sqrt{2}}\matrix{1&1\\1&-1}
\end{equation*}
the phase gate and the Hadamard gate respectively. 
It is well-known that these gates generate the Clifford group on one qubit.
\subsection{Some structural results on the Clifford hierarchy}
In this section we list some fundamental results that belong to the Clifford hierarchy folklore, and that we will reference throughout the paper.
\begin{theo}[\cite{ZXI08}]\label{T-closed}
\begin{alphalist}
\item The levels of the Clifford hierarchy are closed under multiplication by Clifford gates. That is, if $U\in \cC^{(k)}$ and $C_1,C_2\in \cC^{(2)}$ then $C_1UC_2\in \cC^{(k)}$.
\item Diagonal gates in each level form a group.
\end{alphalist}
\end{theo}
For $U\in\U(2^j)$, let $\sfC^{(i)}(U) \in \U(2^{i+j})$ denote a controlled-$U$ gate where the first $i$ qubits are control qubits and the last $j$ qubits are targets. 
Note that this arrangement is done without loss of generality since the target qubits can be changed with SWAP gates (that is, Clifford gates) and by Theorem~\ref{T-closed}, this does not affect the level of hierarchy.

The following result is well-known, which we list here for reference.
\begin{theo}\label{T-diagonal}
We have that $\sfC^{(k)}(Z) \in \cC^{(k+1)}$. More generally, we have that $\sfC^{(i)}(\!\sqrt[2^j]{Z})\in \cC^{(i+j+1)}$~\cite{ZXI08}, and these gates generate the group of diagonal gates in the respective level~\cite{CGK17}.
As a corollary, since $\sfC^{(k)}(X)$ and $\sfC^{(k)}(Z)$ only differ by Clifford gates (conjugation by the Hadamard gate), they belong to the same level of the hierarchy.
\end{theo}
\begin{theo}[\cite{xu2026controlledjumpcliffordhierarchy}]\label{T-periodicity}
Let $C\in \cC^{(2)}$. If $C$ has {\bf Pauli periodicity} $k$, that is, the smallest natural number such that $C^{2^k}\in \cP$, then $\sfC(C)\in \cC^{(k+2)}\setminus\cC^{(k+1)}$.
\end{theo}
\begin{lem}\label{L-facts}
\begin{alphalist}
\item If $C\in \cC_n^{(2)}$ is diagonal then $C^2\in \cP_n$.
\item If $U\in \cC_n^{(3)}$ is diagonal then $U^2\in \cC_n^{(2)}$.
\item If $C \in \cC^{(2)}$ is diagonal then  $\sfC(C)\in \cC^{(3)}$.
\end{alphalist}
\end{lem}
\begin{proof}
Part (a) is obvious. 
For (b), note that for any Pauli $P$, we have that
\begin{equation*}
U^2P(U^\dagger)^2 = U(UPU^\dagger P^\dagger)PU^\dagger = (UPU^\dagger P^\dagger)(UPU^\dagger P^\dagger)P \in \cP_n.
\end{equation*}
Above, the second equality follows by the fact that both $U$ and $PU^\dagger P^\dagger$ are diagonal, and thus $UPU^\dagger P^\dagger$ commutes with $U$. Finally, since $U \in \cC_n^{(3)}$, we have that $UPU^\dagger P^\dagger\in\cC_n^{(2)}$, and the final statement follows by (a) after inserting $P^\dagger P$ on the right.
Finally, (c) follows by (a) along with Theorem~\ref{T-periodicity}.
\end{proof}
\begin{rem}[General conjugation strategy]\label{R-gen-strat}
We recall that a Pauli gate is either block-diagonal or block-off-diagonal and can be expressed as
\begin{equation}\label{e-gen-strat}
P = \begin{bmatrix} P_1 & \\ & \pm P_1 \end{bmatrix} \quad \text{or} \quad P = \begin{bmatrix} & P_1 \\ \pm P_1 & \end{bmatrix},
\end{equation}
where $P_1$ is a generic Pauli gate. 
We consider conjugation of these two cases separately.

Conjugation with a controlled gate $\sfC(U)$ boils down to conjugation of the blocks with $U$. First, note that since $\sfC(U)Z_1\sfC(U)^\dagger = Z_1$ and $\sfC(U)(XZ\otimes P)\sfC(U)^\dagger = \sfC(U)(X\otimes P)\sfC(U)^\dagger\cdot Z_1$, we can discard the $\pm$ in~\eqref{e-gen-strat} and focus on the conjugation of $I\otimes P,\,X\otimes P$.
For the former case, we have that
\begin{equation}\label{e-conj-diag}
\sfC(U) (I\otimes P)  \sfC(U^\dagger) = X_1 \cdot \sfC(P) \cdot X_1 \cdot \sfC(U P U^\dagger).
\end{equation}
Since $X_1 \cdot \sfC(P) \cdot X_1\in \cC^{(2)}$, the hierarchy level of $\sfC(U)$ is only impacted by $\sfC(U P U^\dagger)$.
For the latter case, we have that 
\begin{align}
\sfC(U) (X\otimes P) \sfC(U^\dagger)  = \matrix{&PU^\dagger\\UP&}=\matrix{P&\\&I}\matrix{&U^\dagger\\ U&}\matrix{I&\\&P}\label{e-conj-offdiag}
\end{align}
Thus, since the outer two gates are Clifford, the hierarchy level of $\sfC(U)$ is only impacted by the middle factor, which we will denote ${\sf W}(U)$ throughout the paper.
\end{rem}

\section{Lifting the Clifford group}\label{Section3}
Let $C \in \cC_n^{(2)}$. Then, by definition, $C$ conjugates a Hermitian Pauli to another Hermitian Pauli. Let us focus on the generators $X_i = E({\bf e}_i,{\bf0}),Z_i = E({\bf0},{\bf e}_i)$ of the Pauli group, and let 
\begin{equation}\label{e-conj}
CX_iC^\dagger = \pm E(\ba_i,\bb_i), \quad CZ_iC^\dagger = \pm E(\bc_i,\bd_i),
\end{equation}
Let $F_C$ denote the $2n\times 2n$ matrix formed by stacking the vectors $(\ba_i,\bb_i),(\bc_i,\bd_i)$. 
Then by construction, for any Hermitian Pauli gate $E(\ba,\bb)$,~\eqref{e-conj} reads as
\begin{equation*}\label{e-conj1}
CE(\ba,\bb)C^\dagger = \pm E((\ba,\bb)F_C).
\end{equation*}
It is well-known that $F_C$ is a {\bf symplectic matrix}, which means that it satisfies
\begin{equation*}
F_C\Omega_n F_C^\top = \Omega_n, \quad \Omega_n = \matrix{0_n&I_n\\I_n&0_n}.
\end{equation*}
The {\bf symplectic inner product} in $\F_2^{2n}$ is defined as $\inners{\bu}{\bv} = \bu\Omega_n\bv^\top$.
A symplectic matrix $F$ is called {\bf hyperbolic} if $\inners{\bv F}{\bv}=0$ for all $\bv\in \F_2^{2n}$.
The {\bf residue space} is defined as
\begin{equation*}
\Res(F) = \rs(I+F) = \{\bv+\bv F\mid \bv\in \F_2^{2n}\}.
\end{equation*}
Here $\rs(\bullet)$ is used to denote the row space of a matrix.
\begin{rem}\label{R-notes}
\begin{alphalist}
\item Note that if $C\in \cC^{(2)}$ is Hermitian then $F_C$ is an {\bf involution}, meaning $F_C^2 = I$. Conversely, if $F_C$ is an involution, then $C^2\in \cP$ and $C$ has Pauli periodicity $1$.
\item Let $F$ be a hyperbolic involution. Then, the dimension $r$ of its residue space is even; see~\cite[Remark 4.5]{bastioni2026climbingcliffordhierarchy} for instance.
Additionally, its residue space is {\bf isotropic}, meaning every two vectors are orthogonal with respect to the symplectic inner product.
\item If $C$ is Hermitian and $F_C$ is hyperbolic, then $C$ is {\bf Clifford-diagonalizable}, meaning that there exists another Clifford gate $C_1$ such that $C_1CC_1^\dagger$ is diagonal.
\end{alphalist}
\end{rem}
\begin{rem}\label{R-cliff-diag}
It was shown in~\cite[Theorem 3.6]{bastioni2026climbingcliffordhierarchy} that if $C$ is a Hermitian Clifford gate such that $\sq(C)\in\cC^{(3)}$, then $F_C$ is a hyperbolic involution. This result was further generalized in~\cite[Lemma D.13]{WangZhang2026} in the following way. Let $U$ be a Hermitian gate in the hierarchy and write its Pauli expansion as $U=\sum_{\bv\in\F_2^{2n}}c_\bv E(\bv)$. If $\sq(U)$ also belongs to the hierarchy, then its support~\cite{PRTC20} $\sup(U)=\{\bv\mid c_\bv\neq 0\}$ is isotropic. Moreover, the last part of their proof shows that $\sup(U)$ is isotropic whenever $UEU$ commutes with $E$ for every Hermitian Pauli gate $E$. In either case, $U$ is Clifford-diagonalizable; see~\cite[Algorithm 1]{RCKP20}.

Thus, lifting Hermitian hierarchy gates via square roots reduces to lifting diagonal hierarchy gates. Indeed, if $CUC^\dagger=D$ for some Clifford $C$ and diagonal $D$, then $\sq(U)=C^\dagger\sq(D)C$ and thus $\sq(U)$ and $\sq(D)$ belong to the same level.
\end{rem}

The main goal of this section is to prove the following result.

\begin{theo}\label{T-main-cliff}
Let $C$ be a Hermitian Clifford gate such that $CEC$ commutes with $E$ for any Hermitian Pauli $E$. Then $\sq(C)\in \cC^{(4)}$.
\end{theo}

Before proving Theorem~\ref{T-main-cliff}, we point out that it extends~\cite[Theorem 4.6]{bastioni2026climbingcliffordhierarchy} which characterizes the Hermitian Clifford gates whose square root is a third level gate.
As we will see, our extended result can also be seen as a special case of Theorem~\ref{T-sqmCliff}. However, we include an alternative elementary proof of this special case that relies on Clifford transvections.

Let $E\in \cP$ be Hermitian. Then $\sq(\pm E) = (I\pm i E)/\sqrt{2}\in \cC^{(2)}$ is called a {\bf Clifford transvection}, and it is well-known that they generate $\cC^{(2)}$~\cite{PVT21,OMeara}.
In what follows, let $C\in \cC^{(2)}$ be a Hermitian gate such that $CEC$ commutes with $E$ for every $E\in \cP$.
We will show $\sq(C)\in \cC^{(4)}$ by conjugating twice and writing the final result as a product of transvections.
We will need the following auxiliary result.
\begin{lem}\label{L-aux1}
Let $E,E'$ be two commuting Hermitian Pauli gates. Then, for $E_\pm = (I\pm E)/2$, we have that $E_+ + \varepsilon E_-E'\in \cC^{(2)}$ for $\varepsilon = \pm1$.
\end{lem}
\begin{proof}
Since $E,E'$ commute, we have that $EE'$ is Hermitian. Direct computation shows that
\begin{equation*}
E_+ + \varepsilon E_-E' = \frac{1+i}{\sqrt{2}}\cdot\frac{I-iE}{\sqrt{2}}\cdot\frac{I-i\varepsilon E'}{\sqrt{2}}\cdot\frac{I+i\varepsilon EE'}{\sqrt{2}}
\end{equation*}
and this proves the claim.
\end{proof}

We now proceed with the main argument.

Let $E' = CEC$, which by assumption commutes with $E$. Then, $E'' = EE'$ is Hermitian, and $CE''=E''C$. 
We have
\begin{align*}
\sq(C)E\sq(C)^\dagger & = \frac{1}{2}(E-iEC+iCE+CEC)\\
& = \frac{1}{2}(E-iEC+iE'C+E') & \text{since } E = CE'C\\
& = \frac{1}{2}(E-iEC+iEE''C + EE'') & \text{since } E' = EE''\\
& = E(E''_+ -iE''_-C).
\end{align*}
Next, let us denote $U = E''_+ -iE''_-C$. 
For any Hermitian 
$P\in \cP$, and letting $P' = PCPC$, one straightforwardly verifies that
\begin{equation*}
UPU^\dagger = \begin{cases}P(E_+''+E_-''P'),& \text{if } PE''=E''P,\\iP(E_-'' - E_+''P')C,& \text{if } PE''=-E''P.\end{cases}
\end{equation*}
First, let us show that $E''$ and $P'$ commute. Let $R$ be the Hermitian Pauli corresponding to $EP$ (that is $R=EP$ if $EP=PE$ and $R = iEP$ if $EP=-EP$) and let $R' = RCRC$. By assumption $R$ and $CRC$ commute so $R'$ is also Hermitian. We also have $R' = EP'EE'' = \varepsilon P'E''$, where $\varepsilon=\pm1$.
But then $(R')^\dagger = \varepsilon (P'E'')^\dagger = \varepsilon E''P'$, and since $R'$ is Hermitian, the statement follows.

Finally, since $P'$ and $E''$ commute, and Lemma~\ref{L-aux1} applies. Thus, we have $UPU^\dagger\in \cC^{(2)}$, which implies $U\in \cC^{(3)}$ and ultimately $\sq(C)\in \cC^{(4)}$.\hfill \qed
\begin{rem}
As a byproduct of the above, we have shown that if $C$ is Hermitian Clifford and $E$ Hermitian Pauli that commutes with $C$ then $U = E_+ - iE_-C$ is a third level gate. Note here that $U$ acts as identity on the $+1$ eigenspace of $E$ and as $-iC$ on the $-1$ eigenspace of $E$, and as such, it is simply a controlled Clifford gate. Since $C$ is Hermitian, its Pauli periodicity is $1$ and thus $U\in \cC^{(3)}$ also follows from Theorem~\ref{T-periodicity}.
\end{rem}

Theorem~\ref{T-main-cliff} can be generalized for consecutive square roots. For this generalization, we need the following lemma along with some preparation.

\begin{lem}\label{L-sq-Pauli}
Let $\{E_1,\ldots, E_N\}$ be any number of commuting Hermitian Pauli gates. Then $U_m = \prod_{j=1}^N\sq_m(E_j) \in \cC^{(m+1)}$.
\end{lem}
\begin{proof}
We will induct on $m$. Note first that the statement is clear for $m=0,1$ as $U_m$ is a product of Pauli and Clifford gates, respectively. 
Let $E$ be any Hermitian Pauli gate. Then $EE_jE=\varepsilon_jE_j$ for $\varepsilon_j = \pm1$.
We then have
\begin{equation*}
U_mEU_m^\dagger E= \prod_{j=1}^N {\sf exp}\left(\frac{i(1-\varepsilon_j)\pi}{2^{m+1}}E_j\right) = \prod_{j':\varepsilon_{j'}=-1} {\sf exp}\left(\frac{i\pi}{2^{m}} E_{j'} \right),
\end{equation*}
where the second equality follows by the fact that if $\varepsilon_j=1$ then the corresponding factor is the identity.
By induction, we have $U_mEU_m^\dagger E\in \cC^{(m)}$, and the result follows.
\end{proof}

Let $C\in \cC^{(2)}$ be a Hermitian Clifford gate such that $CEC$ commutes with $E$ for all $E\in \cP$.
As discussed in Remark~\ref{R-notes}(b), $r = \dim(\Res(F_C))$ is even.
Since $\sup(C)$ is a coset of $\Res(F_C)$, see~\cite{PRTC20}, we can write
\begin{equation*}\label{e-Pauli-sup}
C = \frac{1}{\sqrt{2^r}}\sum_{\bv\in\sup(C)}\varepsilon_\bv E(\bv), \quad \varepsilon_\bv=\pm1,
\end{equation*}
where all the summands commute by Remark~\ref{R-cliff-diag}.
We have the following.
\begin{theo}\label{T-cliff-sq}
With the same notation as above, $\sq_m(C)\in \cC^{(m+1+r/2)}$.
\end{theo}
\begin{proof}
Let $U_m = \sq_m(C)$. Since the summands in~\eqref{e-Pauli-sup} commute, we have that
\begin{equation*}
U_m = {\sf exp}\left(\frac{i\pi}{2^{m+1+r/2}}\sum_{\bv} \varepsilon_\bv E(\bv)\right) = \prod_\bv{\sf exp}\left(\frac{i\varepsilon_\bv\pi}{2^{m+1+r/2}}  E(\bv)\right),
\end{equation*}
and the result follows by Lemma~\ref{L-sq-Pauli}.
\end{proof}
\begin{rem}
Recall that the levels of the Clifford hierarchy are not closed under multiplication. Thus, Lemma~\ref{L-sq-Pauli} is required. We also point out here that the commutativity assumption is necessary, since, for instance $\sq_2(X)\cdot \sq_2(Z)\notin \cC^{(3)}$.
\end{rem}
\begin{rem}\label{R-sqmcliff}
The argument of Theorem~\ref{T-main-cliff} can be extended to $U_m = \sq_m(C)$. Indeed, defining $\widehat{E} := ECEC$ and $\widehat{E}_\pm = (I\pm\widehat{E})/2$, we have
\begin{equation*}
U_mEU_m^\dagger = (\widehat{E}_++U_{m-1}\widehat{E}_-)E.
\end{equation*}
Conjugating $E'$ with $V_m = \widehat{E}_++U_{m-1}\widehat{E}_- = (I - \widehat{E}_-)+U_{m-1}\widehat{E}_-$, (and setting $\widehat{E'} = E'CE'C)$ we obtain
\begin{equation*}
V_mE'V_m^\dagger = \begin{cases}
\left((I - \widehat{E}_-\widehat{E'}_-) + U_{m-2}\widehat{E}_-\widehat{E'}_- \right)E',& \text{if }E'\widehat{E}=\widehat{E}E',\\
\left(\cos(\pi/2^m) + i\sin(\pi/2^m)C(\widehat{E}_-- \widehat{E'}\widehat{E}_+) \right)E',& \text{if }E'\widehat{E}=-\widehat{E}E'.
\end{cases}
\end{equation*}
For the case $E'\widehat{E}=-\widehat{E}E'$, as in Lemma~\ref{L-aux1}, we have that $\widehat{E}_-- \widehat{E'}\widehat{E}_+$ is a Clifford gate (since $\widehat{E}, \, \widehat{E'}$ commute), which in this case is also Hermitian and commutes with $C$. Thus, $\widehat{C} = C(\widehat{E}_-- \widehat{E'}\widehat{E}_+)$ is Hermitian and $V_mE'V_m^\dagger = \sq_{m-1}(\widehat{C})E'$.
For the case $EE'=E'E$, we see that $V_mE'V_m^\dagger$ is (up to $E'$) a controlled rotation determined by the projection $\widehat{E}_-\widehat{E'}_-$. 
Based on these two facts, one can induct on $m$ to show that $U_m\in \cC^{(2m+2)}$.
We omit the full details here because this case can be seen as a special case of Theorem~\ref{T-sqmCliff} (see also Corollary~\ref{C-sqmCliff}).
\end{rem}

\section{Lifting higher levels}\label{Section4}
Every diagonal $n$-qubit gate $U$ can be written as $U = \sum_{\bx\in \F_2^n}c_\bx\ket{\bx}\bra{\bx}$. 
The characterization of~\cite{CGK17} shows that diagonal gates in the Clifford hierarchy have, up to global phase, coefficients of the form
\begin{equation*}\label{e-coeff}
c_\bx = {\sf exp}\left(\frac{2\pi i }{2^t}f(\bx)\right), \quad f:\F_2^n\rightarrow \Z_{2^t}. 
\end{equation*}
We will refer to $t$ as the {\bf precision} and to $f$ as the {\bf phase polynomial}, which in conjunction fully characterize the level of the diagonal gate.
For a fixed precision, the phase polynomial $f$ completely determines the diagonal gate $D_f$.
In general, as we will see, the level depends on both the degrees of its monomials and the 2-adic valuations of their coefficients.
Note also that for Hermitian gates we must have $c_\bx = \pm1$ and thus the precision is necessarily 1, and the hierarchy level of $D_f$ is precisely $\deg(f)$.
For $m\geq 1$, we will define an invariant $\ell_m(f)$, which will determine the level of $\sq_m(D_f)$.

Let $f:\F_2^n\rightarrow \F_2$ and let \(q_1(\bx),\ldots,q_N(\bx)\) be the monomials of $f$ with nonzero coefficient, that is, $f(\bx)=q_1(\bx)\oplus\cdots\oplus q_N(\bx)$, where \(\oplus\) denotes addition modulo \(2\) (to distinguish from integer addition). 
It will be convenient to rewrite this modulo \(2\) sum as an ordinary integer-valued expression. Using the standard identity
\begin{align}
q_1\oplus\cdots\oplus q_N &= \sum_{j=1}^{N}q_j-2\left(\sum_{1\leq j<k\leq N}q_jq_k\right)+4\left(\sum_{1\leq j<k<\ell\leq N}q_jq_kq_\ell\right)-\cdots\notag\\
&=\sum_{\emptyset\neq T\subseteq[N]}(-2)^{|T|-1}\prod_{j\in T}q_j,\label{e-tildef}
\end{align}
we may rewrite $f$ as an integer-valued polynomial.
For $R\subseteq[n]$, we write $\bx_R:=\prod_{i\in R}x_i$.
For each monomial $q_j$, let $S_j\subseteq[n]$ denote its support, that is the set of indices of the variables appearing in $q_j$, so that $q_j(\bx)=\bx_{S_j}:=\prod_{i\in S_j}x_i$.
Thus, for every nonempty $T\subseteq[N]$, $\prod_{j\in T}q_j(\bx)=\bx_{\bigcup_{j\in T}S_j}$,
where we use $x_i^r=x_i$ for $x_i\in\{0,1\}$. Hence, different subsets $T$ may give rise to the same monomial $\bx_R$. After collecting all such contributions, we obtain
\begin{align} \label{widetildef}
\widetilde f(\bx)=\sum_{R\subseteq[n]}c_R\bx_R, \qquad\text{where}\qquad c_R=\sum_{\substack{\emptyset\neq T\subseteq[N]\\ \bigcup_{j\in T}S_j=R}}(-2)^{|T|-1}.    
\end{align}
By construction, $\widetilde f(\bx)=f(\bx)$ for every $\bx\in\F_2^n$. For each $c_R\neq0$, write $c_R=2^{a_R}b_R$, where $b_R$ is odd. For $m\geq1$, define
\begin{align}\label{e-lmf}
\ell_m(f)=\max_{\substack{R\subseteq[n]\\ c_R\neq0,\ a_R<m+1}}\left\{|R|+m-a_R\right\}.   
\end{align}
\begin{exa}\label{exa-lmf}
Let $f(\bx) = x_1 x_2 x_3 \oplus x_1 x_2 x_4$.
Here,
$f = q_1(\bx) \oplus q_2(\bx)$ with $q_1(\bx) = x_1 x_2 x_3$ and $q_2(\bx) = x_1 x_2 x_4$.
The monomials $q_1(\bx)$ and $q_2(\bx)$ have supports $S_1 = \{1, 2, 3\}$ and $S_2 = \{1, 2, 4\}$ respectively.
Thus, the integer-valued representation of $f(\bx)$ is
\begin{align}
\widetilde{f}(\bx) &= q_1(\bx) + q_2(\bx) - 2q_1(\bx)q_2(\bx)\notag\\
& = x_1 x_2 x_3 + x_1 x_2 x_4 - 2x_1 x_2 x_3 x_4.\label{e-f-exa}
\end{align}
We have the following options on~\eqref{widetildef}:
\begin{center}
\begin{tabular}{c|c|c|c}
$T$ & $R = \bigcup_{j \in T} S_j$ & $c_R$ & $a_R$ \\
\hline
$\{1\}$ & $\{1, 2, 3\}$ & $1$ & $0$ \\
$\{2\}$ & $\{1, 2, 4\}$ & $1$ & $0$ \\
$\{1, 2\}$ & $\{1, 2, 3, 4\}$ & $-2$ & $1$
\end{tabular}
\end{center}
For every $m \ge 1$, all three variables $a_R$ satisfy $a_R < m+1$. Hence, from~\eqref{e-lmf}, we have
\begin{align*}
\ell_m(f) &= \max_{\substack{R \subseteq [4]\\c_R \neq 0, a_R < m+1 \\ }} \{ |R| + m - a_R \} \\
&= \max \{ 3 + m - 0, 3 + m - 0, 4 + m - 1 \} \\
&= m + 3.
\end{align*}
\end{exa}
\begin{lem}\label{L-lmf}
Let $f:\F_2^n\rightarrow \F_2$ be such that $\deg(f) = k\geq1$. 
Then $m+k\leq \ell_m(f) \leq (m+1)k$. Moreover, every value in this range is achievable.
\end{lem}
\begin{proof}
Since $\deg(f)=k$, there exists a monomial $q_{j_0}$ of degree $k$, that is, there exists $S\subseteq [n]$ such that $|S|=k$ and  $q_{j_0}(\bx) = \bx_S$.
Thus, the choice of $T = \{j_0\}$ in~\eqref{e-tildef} contributes $\bx_S$ with coefficient $(-2)^{|T|-1} = 1$.
Any other contribution producing the same monomial $\bx_S$ must come from a subset $T$ with $|T|\geq 2$, and therefore the coefficient $(-2)^{|T|-1}$ is even. Therefore, $c_S$ is odd, and thus $a_S=0$, which yields the lower bound $\ell_m(f) \geq |S|+m = m+k$.

Now let $R\subseteq [n]$ be such that $c_R\neq0$ and $a_R<m+1$. Let $t$ be the smallest number of monomials of $f$ whose product gives $\bx_R$. 
Since every monomial of $f$ has degree at most $k$, we have \(|R|\leq kt.\) Furthermore, every contribution to $c_R$ involves at least $t$ monomials, and therefore contains the factor $2^{t-1}$. 
Hence, $a_R\geq t-1$. Since $a_R<m+1$, we also have $t\leq m+1$.
Finally, 
\begin{align*}
|R|+m-a_R &\leq kt+m-(t-1)\\
&=m+1+(k-1)t\\
&\leq(m+1)k.
\end{align*}

Next, we show that every value within the range is achieved by some $f$. 
We will do so by explicitly constructing the required $f$.
Let $L = m+k+\d$ for $0\leq \d\leq m(k-1)$.
Choose integers $a_1,\ldots, a_t,\, t\leq m,\, 1\leq a_j\leq k-1$ such that $\d = a_1+\cdots+a_t$.
Take pairwise disjoint sets $S_0,S_1,\ldots, S_t$ satisfying $|S_0|=k,\,|S_j| = a_j+1$ for $1\leq j \leq t$ and consider $f(\bx) = \bx_{S_0}\oplus\bx_{S_1}\oplus\cdots \oplus\bx_{S_t}$.
Because the sets $S_0,\ldots, S_t$ are disjoint, for every nonempty set $J\subseteq\{0,\ldots,t\}$ the monomial $\bx_{\cup_{j\in J}S_j}$ occurs uniquely in the integer expansion~\eqref{e-tildef} with coefficient $(-2)^{|J|-1}$.
Since $a_R=|J|-1\leq t\leq m$, every such monomial contributes to~\eqref{e-lmf}. Moreover,
\[
|R|+m-a_R
=m+1+\sum_{j\in J}(|S_j|-1).
\]
Since $|S_j|\geq 1$ for all $j$, the maximum is attained when $J=\{0,1,\ldots,t\}$. Hence,
\[
\ell_m(f) =m+1+(k-1)+\sum_{j=1}^t a_j =m+k+\delta=L,
\]
and this concludes the proof.
\end{proof}

With this notation, we have the following result.
\begin{theo}\label{T-sqmCliff}
Let $D_f\in \cC^{(k)}\setminus\cC^{(k-1)}$ be a non-scalar Hermitian diagonal gate, and let $f$ be its associated phase polynomial. Then, for every $m\geq1$,
\begin{equation*}
\sq_m(D_f) \in \cC^{(\ell_m(f))}\setminus \cC^{(\ell_m(f)-1)},
\end{equation*}
where $m+k\leq \ell_m(f)\leq (m+1)k$. Moreover, every level in the interval $\{m+k,\ldots, (m+1)k\}$ is achieved.
That is, if $m+k\leq m_0\leq (m+1)k$, then there exists a phase polynomial $f_0$ such that $\sq_m(D_{f_0})\in \cC^{(m_0)}\setminus \cC^{(m_0-1)}$.
\end{theo}
\begin{proof}
Note that the second part of the statement follows directly form Lemma~\ref{L-lmf}.
Next, since $D_f$ is assumed to be Hermitian, we have that $D_f\ket{\bx} = (-1)^{f(\bx)}\ket{\bx}$, and since $(-1)^{f(\bx)} = 1-2f(\bx)$, we have that 
\begin{equation}\label{sq_m-action}
\sq_m(D_f)\ket{\bx} = {\sf exp}\left(\frac{i\pi}{2^{m+1}}\right)\cdot {\sf exp}\left(-\frac{2\pi i}{2^{m+1}}f(\bx)\right)\ket{\bx}.
\end{equation}
Ignoring the phase, and using the fact that $\widetilde{f}(\bx) = f(\bx)$, we have that 
\begin{equation*}
\sq_m(D_f)\ket{\bx} \sim {\sf exp}\left(-\frac{2\pi i}{2^{m+1}}\widetilde{f}(\bx)\right) = \prod_{R\subseteq[n]}{\sf exp}\left(-\frac{2\pi i}{2^{m+1}}c_R\bx_R\right).
\end{equation*}
Consider a nonzero coefficient $c_R$ and recall that $c_R = 2^{a_R}b_R$ with $b_R$ odd.
If $a_R\geq m+1$ then the corresponding phase is trivial.
Thus, we only need to consider $a_R < m+1$, in which case the phase is
\begin{equation*}
{\sf exp}\left(-\frac{2\pi i}{2^{m+1}}c_R\bx_R\right) = {\sf exp}\left(-\frac{2\pi i}{2^{m+1-a_R}}b_R\bx_R\right)
\end{equation*}
This term has precision $m+1-a_R$ and the monomial has degree $|R|$, and hence it belongs to level $|R|+m-a_R \leq \ell_m(f)$.
Moreover, by the definition of $\ell_m(f)$, there exists some $R$ with $a_R<m+1$ such that $\ell_m(f)=|R|+m-a_R$.
Since $b_R$ is odd, the corresponding term has exactly precision $m+1-a_R$. 
Hence, by the characterization of diagonal gates in the Clifford hierarchy, it does not belong to $\cC^{(\ell_m(f)-1)}$. Therefore, $\sq_m(D)\in\cC^{(\ell_m(f))}\setminus\cC^{(\ell_m(f)-1)}$.
\end{proof}
\begin{exa}[Example~\ref{exa-lmf} continued]
Let $U = \sum_{\bx \in \mathbb{F}_2^4} (-1)^{f(\bx)} |\bx\rangle\langle \bx|\in \cC^{(3)}\setminus\cC^{(2)}$, with
$f(\bx) = x_1 x_2 x_3 \oplus x_1 x_2 x_4$.
Since $\ell_m(f) = m+3$, we have $\sq_m(U) \in \cC^{(m+3)}\setminus\cC^{(m+2)}$. Moreover, the action of $\sq_m$ on the basis state is given by~\eqref{sq_m-action}. 
We expand $f(\bx)$ as in~\eqref{e-f-exa} and have that 
\[\sq_m(U)\ket{\bx}={\sf exp}\left(\frac{i\pi}{2^{m+1}}\right)\cdot {\sf exp}\left(-\frac{i\pi x_1 x_2 x_3}{2^m}\right)\cdot {\sf exp}\left(-\frac{i\pi x_1 x_2 x_4}{2^m}\right) \cdot {\sf exp}\left(\frac{i\pi x_1 x_2 x_3 x_4}{2^{m-1}}\right),\] 
where the first factor is the global phase and the latter are exactly the multi control-$Z$-rotations.
Consequently, 
\[\sq_m(U)={\sf exp}\left(\frac{i\pi}{2^{m+1}}\right)\cdot \sfC^{(2)}(Z^{-\frac{1}{2^m}})_{1,2,3}\cdot \sfC^{(2)}(Z^{-\frac{1}{2^m}})_{1,2,4}\cdot \sfC^{(3)}(Z^{\frac{1}{2^{m-1}}})_{1,2,3,4} .\] 
Thus, by~\ref{T-diagonal} we have, $\sq_m(U) \in \cC^{(m+3)}\setminus\cC^{(m+2)}$. 
\end{exa}
\begin{rem}\label{R-sqmU}
Let $U\in \cC^{(k)}\setminus\cC^{(k-1)}$ be a non-scalar Hermitian gate such that $UEU$ commutes with $E$ for every $E\in\cP$.
By Remark~\ref{R-cliff-diag}, $U$ is Clifford-diagonalizable, that is, there exists $C\in \cC^{(2)}$ such that $CUC^\dagger = D_f$ where $D_f\in \cC^{(k)}$ is Hermitian diagonal and $f$ is its associated phase polynomial.
Applying Theorem~\ref{T-sqmCliff} to $D_f$, we obtain
\begin{equation*}
\sq_m(U) \in \cC^{(\ell_m(f))}\setminus \cC^{(\ell_m(f)-1)}.
\end{equation*}
\end{rem}

Theorem~\ref{T-sqmCliff} can also be used to generalize Theorem~\ref{T-cliff-sq}; see also Remark~\ref{R-sqmcliff}.
\begin{cor}\label{C-sqmCliff}
Let $C$ be a non-scalar Hermitian Clifford gate such that $F_C$ is hyperbolic, and let $r=\dim(\Res(F_C))$. 
Then, for every $m\geq1$,
\[
\sq_m(C)\in\cC^{(m+1+{\sf min}\{r/2,m+1\})}\setminus\cC^{(m+{\sf min}\{r/2,m+1\})}.
\]
\end{cor}
\begin{proof}
If $r=0$, then $C\in\cP$, and the result follows directly from Theorem~\ref{T-sqmCliff}. Hence, we may assume that $r>0$. Since $F_C$ is hyperbolic, $CEC$ commutes with $E$ for every Hermitian Pauli gate $E$. Thus, by Remark~\ref{R-cliff-diag}, we may assume that $C$ is Hermitian diagonal after conjugation by a Clifford gate.
Since the phase polynomial of diagonal Clifford gates are quadratic, after possibly another conjugation by Clifford gate, since $F_C$ is hyperbolic, we may assume that
the quadratic part of the phase polynomial $f$ is $x_1x_2\oplus x_3x_4\oplus\cdots\oplus x_{2s-1}x_{2s}$ where $r=2s$ (recall that $r$ is even for hyperbolic involutions)~\cite{Grove2002}.
By Theorem~\ref{T-sqmCliff}, it is enough to compute $\ell_m(f)$. 
Consider a monomial $\bx_R$ in the integer  expansion~\eqref{e-tildef}, where 
$R\subseteq[n]$, and let $t$ be the smallest number of monomials of $f$ whose product gives $\bx_R$, $p$ of which are quadratic. Then $|R|\leq t+p$ and $a_R\geq t-1$, so
\[
|R|+m-a_R\leq t+p +m-(t-1) = p+m+1.
\]
Since $p\leq s$ and $a_R<m+1$ 
implies $t\leq m+1$, we have $p\leq m+1$. Hence $\ell_m(f)\leq m+1+{\sf min}\{s,m+1\}$.

Conversely, taking $p={\sf min}\{s,m+1\}$ of the disjoint quadratic monomials gives a monomial of degree $2p$ whose coefficient is divisible by exactly $2^{p-1}$. Therefore,
\[
\ell_m(f)\geq 2p+m+1-(p-1)-1=m+1+p.
\]
Thus \(\ell_m(f)=m+1+{\sf min}\{s,m+1\}=m+1+{\sf min}\{r/2,m+1\},\) 
and the result follows from Theorem~\ref{T-sqmCliff}.
\end{proof}
\begin{rem}
With the same notation as in Corollary~\ref{C-sqmCliff}, note that
\begin{equation*}
m+1+{\sf min}\{r/2,m+1\}   = 
\begin{cases}
m+1+r/2,&\text{if }r < 2m+2,\\ 2m+2,&\text{if }r\geq2m+2.
\end{cases}
\end{equation*}
Thus, Theorem~\ref{T-cliff-sq} and Remark~\ref{R-sqmcliff} can be seen as a corollary of Corollary~\ref{C-sqmCliff}.
\end{rem}

We now discuss combinations of square roots with controls.

\begin{prop}\label{P-sq-control}
Let $U\in \cC^{(k)}\setminus\cC^{(k-1)}$ be a non-scalar Hermitian and Clifford-diagonalizable gate. 
If $\sq_m(U)\in \cC^{(\ell)}\setminus\cC^{(\ell-1)}$, then, for every $r\geq 1, \sq_m(\sfC^{(r)}(U))\in \cC^{(\ell+r)}\setminus\cC^{(\ell+r-1)}$.
\end{prop}
\begin{proof}
Let $C\in \cC^{(2)}$ be such that $CUC^\dagger = D_f\in \cC^{(k)}\setminus \cC^{(k-1)}$.
By Theorem~\ref{T-sqmCliff} and Clifford invariance of the hierarchy, we have $\ell=\ell_m(f)$.
The associated phase polynomial of $\sfC^{(r)}(D_f)$ is $g(t_1,\ldots, t_r,\bx) = t_1t_2\cdots t_rf(\bx)$, and its integer-valued representation is
\begin{equation*}
\widetilde g(t_1,\ldots,t_r,\bx)=t_1\cdots t_r\widetilde f(\bx)=\sum_{R\subseteq[n]}c_Rt_1\cdots t_r\bx_R.    
\end{equation*}
Thus, every monomial has $r$ additional variables, while its coefficient remains unchanged. Consequently,
\begin{equation*}
\ell_m(g)=\max_{\substack{R\subseteq[n]\\c_R\neq0,\ a_R\leq m}}\bigl\{|R|+r+m-a_R\bigr\}=\ell+r.
\end{equation*}
By Theorem~\ref{T-sqmCliff}, $\sq_m(\sfC^{(r)}(D_f))\in\cC^{(\ell+r)}\setminus\cC^{(\ell+r-1)}$. Since $\sfC^{(r)}(U)=(I_{2^r}\otimes C^\dagger)\sfC^{(r)}(D_f)(I_{2^r}\otimes C)$, the result follows from Clifford invariance of the hierarchy.
\end{proof}
\begin{prop}\label{P-sq-control1}
Let $U\in \cC^{(k)}\setminus\cC^{(k-1)}$ be a non-scalar Hermitian and Clifford-diagonalizable gate. 
If $\sq_m(U)\in \cC^{(\ell)}\setminus\cC^{(\ell-1)}$, then, for every $r\geq 1, \sfC^{(r)}(\sq_m(U))\in \cC^{(\ell+r)}\setminus\cC^{(\ell+r-1)}$.
\end{prop}
\begin{proof}
If $k=1$, then, up to Clifford conjugation, $U=Z_1$, and the result follows directly from Theorem~\ref{T-diagonal}. Hence, we may assume that $k\geq 2$. As before, let $C\in \cC^{(2)}$ be such that $CUC^\dagger = D\in \cC^{(k)}\setminus \cC^{(k-1)}$ is Hermitian diagonal, and as always, the statement reduces to $D$.
Let $\theta_m = \pi/2^{m+1}$ and let us denote $U_{m,r} = {\sf diag}(e^{-i\theta_m},\ldots,e^{-i\theta_m},1)$ where $e^{-i\theta_m}$ appears $2^r-1$ times. Up to global phase, we have $U_{m,r} \sim {\sf diag}(1,\ldots, 1,e^{i\theta_m})$, which has precision $m+2$ and phase polynomial $f(\bx) = x_1\cdots x_r$, and thus $U_{m,r}\in \cC^{(m+r+1)}$.
With this notation, we have
\begin{equation}\label{e-control-sq}
\sfC^{(r)}(\sq_m(D)) = (U_{m,r}\otimes I)\cdot \sq_m(\sfC^{(r)}(D)).
\end{equation}
Let $h$ be the phase polynomial of $D$. By Theorem~\ref{T-sqmCliff}, we have $\ell=\ell_m(h)$. Since $\deg(h)=k$, Lemma~\ref{L-lmf} yields $\ell\geq m+k$. 
Since $k\geq 2$, we have that $\ell \geq m+2$ and $U_{m,r}\otimes I\in \cC^{(\ell+r-1)}$.
Since diagonal levels of the hierarchy form a group,~\eqref{e-control-sq} and Proposition~\ref{P-sq-control} imply that $\sfC^{(r)}(\sq_m(D))\in \cC^{(\ell+r)}$.
Moreover, if $\sfC^{(r)}(\sq_m(D))\in \cC^{(\ell+r-1)}$ then
\begin{equation*}
\sq_m(\sfC^{(r)}(D)) = (U_{m,r}^\dagger\otimes I)\cdot \sfC^{(r)}(\sq_m(D)) \in \cC^{(\ell+r-1)},
\end{equation*}
which is a contradiction.
\end{proof}

\section{Lifting the third level}\label{Section5}
In this section we will primarily focus on third level permutation gates and leverage the characterization~\cite{HRT25} to prove some general structural results. 
Before diving into third level permutations, we first lay out some general results.
\begin{lem}\label{L-U2}
Let $U\in \cC^{(k)}$ be such that $U^2 =\pm I$. Then $\sfC(U)\in \cC^{(k+1)}$.
\end{lem}
\begin{proof}
The statement is clearly true for $k=1$. Then, we can induct on $k$ using Remark~\ref{R-gen-strat}. 
The conjugation of $I\otimes P$ by $\sfC(U)$ as in~\eqref{e-conj-diag} will depend on $\sfC(UPU^\dagger)$. For $V = \pm UPU^\dagger\in \cC^{(k-1)}$ we have $V^2 = \pm I$, and by induction we have $\sfC(V)\in \cC^{(k)}$. 
Similarly, the conjugation of $X\otimes P$ as in~\eqref{e-conj-offdiag} will depend on the gate ${\sf W}(U)$. By assumption, we have ${\sf W}(U) = \pm Y \otimes U\in \cC^{(k)}$.
\end{proof} 
\begin{cor}
Let $U\in \cC^{(k)}$ be such that $U^2 = I$.
Then $\sfC^{(r)}(U)\in \cC^{(k+r)}$ for all $r\geq 1.$
\end{cor}

For third level gates these two results can be strengthened.

\begin{theo}
Let $U\in \cC^{(3)}\setminus \cC^{(2)}$ be such that $U^2\in \cP$. Then $\sfC(U)\in \cC^{(4)}\setminus\cC^{(3)}.$
\end{theo}
\begin{proof}
As in Lemma~\ref{L-U2}, we have two cases. The first case of conjugating $I\otimes P$ is straightforward.
Conjugating $X\otimes P$ will depend on the gate ${\sf W}(U)$, and it suffices to show that ${\sf W}(U)\in \cC^{(3)}\setminus\cC^{(2)}$.
We conjugate again with ${\sf W}(U)$ and we again have two cases. In the first case, for a Pauli $Q$, we have
\begin{equation*}
{\sf W}(U)(I\otimes Q){\sf W}(U)  ^\dagger = I\otimes U^\dagger QU\cdot\sfC(U^\dagger Q^\dagger U^2QU^\dagger)\in \cC^{(2)}.
\end{equation*}
This is because the first factor is in $\cC^{(2)}$ since $U\in \cC^{(3)}$. 
For the second factor, since $U^2\in \cP$, we have that $Q^\dagger U^2 Q = \pm U^2$, and thus $U^\dagger Q^\dagger U^2QU^\dagger=\pm I$.
Finally, conjugating $X\otimes I$, we have
\begin{equation*}
{\sf W}(U)(X\otimes I){\sf W}(U)  ^\dagger = X\otimes I \matrix{(U^\dagger)^2&\\&I}\matrix{I&\\&U^2} \in \cC^{(2)},
\end{equation*}
since $(U^\dagger)^2,\, U^2\in \cP$.
\end{proof}

For an $n$-qubit permutation gate $U$, we will denote $\pi:\F_2^n\rightarrow\F_2^n$ its associated permutation on the basis states, that is, $U:\ket{\bx}\mapsto \ket{\pi(\bx)}$.
We will also denote $\pi_j,j=1,\ldots, n$ the associated projections, that is, $\pi(\bx) = (\pi_1(\bx),\ldots,\pi_n(\bx))$. 
We will write $U_\pi$ for emphasis.
Overall, with this notation, we have
\begin{equation*}
U_\pi = \sum_{\bx\in \F_2^n}\ket{\pi(\bx)}\bra{\bx} = \sum_{\bx\in \F_2^n}\ket{(\pi_1(\bx),\ldots,\pi_n(\bx))}\bra{\bx}.
\end{equation*}
Then $\pi^{-1}$ is the permutation associated with $U^\dagger$, that is, $(U_\pi)^\dagger = U_{\pi^{-1}}$.
It is clear that $U_\pi$ is Hermitian if and only if $\pi=\pi^{-1}$, in which case we have $\sfC(U_\pi)$ climbs a level higher due to Lemma~\ref{L-U2}.

We lay out a detailed example of a controlled permutation, which will also guide us toward more general statements.
\begin{exa}\label{exa-toff}
Let $U=\Tof_{1,6,7} \Tof_{2,5,7} \Tof_{3,4,7} \Tof_{2,4,6} \Tof_{1,4,5} \Tof_{1,2,3}\in \cC^{(3)}$ be the permutation gate from~\cite[Example 5.3]{HRT25}. Here $\Tof_{i,j,k}$ denotes the Toffoli gate with qubits $i,j$ as controls and $k$ as target.
We claim that $\sfC(U)\in \cC^{(6)}\setminus\cC^{(5)}$.
Let $\pi$ be its associated permutation.
Note first that $U$ is not Hermitian and the projections $\pi_j,\pi_j^{-1}$ are given by
\begin{equation*}\label{e-perm-C3}
\begin{aligned}
\pi_1(\bx) &= \pi_1^{-1}(\bx)= x_1, & \pi_2(\bx) &= \pi_2^{-1}(\bx)= x_2, \\
\pi_3(\bx) &= \pi_3^{-1}(\bx) = x_3 + x_1 x_2, & \pi_4(\bx) &= \pi_4^{-1}(\bx)= x_4, \\
\pi_5(\bx) &= \pi_5^{-1}(\bx) = x_5 + x_1 x_4, & \pi_6(\bx) &= \pi_6^{-1}(\bx) = x_6 + x_2 x_4\\
\pi_7(\bx)&= x_7 + x_1 x_6 + x_2 x_5 + x_3 x_4 + x_1 x_2 x_4,& \pi^{-1}_7(\bx) &= x_7 + x_1 x_6 + x_2 x_5 + x_3 x_4.
\end{aligned}
\end{equation*}
Note that $\pi$ and $\pi^{-1}$ only differ on the last projection $\pi_7\neq \pi_7^{-1}$.

Conjugating a block-diagonal Pauli with $\sfC(U)$, as seen several times, yields a third level gate. Thus, we focus on the conjugation of off-diagonal Paulis, for which the result will depend on the gate $W={\sf W}(U)$ as in~\eqref{e-conj-offdiag}.
Then $W$ acts as $W\ket{0,\bx} = \ket{1,\pi(\bx)}$ and $W\ket{1,\pi(\bx)} = \ket{0,\pi^{-1}(\bx)}$, with corresponding permutation
\begin{equation*}
\s(c,\bx) = \Big(c+1,\pi(\bx) + c\big(\pi(\bx)+\pi^{-1}(\bx)\big)\Big),
\end{equation*}
where $c=0,1$ stands for the control qubit. The respective projections are
\begin{equation*}
\begin{aligned}
\s_c(c,\bx) &= c+1,\\
\s_i(c,\bx) &=\pi_i(\bx),\quad \text{for } i = 1,\cdots,6,\\
\s_7(c,\bx) &= x_7 + x_1 x_6 + x_2 x_5 + x_3 x_4 + x_1 x_2 x_4 + c x_1 x_2 x_4.
\end{aligned}
\end{equation*}
Note that $\s_7$ has degree 4. Conjugating the diagonal $Z(\bb),\,\bb\in \F_2^8$ with $W$ gives
\begin{equation}\label{e-exa-Wgate}
D_\bb = W Z(\bb) W^\dagger = \sum_{c , \bx} (-1)^{\sum_{i=0}^7 b_i \cdot \sigma_i(c, \bx)} |c, \bx\rangle \langle c, \bx|,
\end{equation}
where the exact phases are
\begin{equation}
\begin{aligned}\label{e-exa-Wgate1}
f_\bb(c,\bx) & = b_0(c+1) +b_1x_1+\cdots+b_7x_7\\
&\phantom{\,=b_0(c+1)}+b_3 x_1 x_2 + b_5 x_1 x_4 + b_6 x_2 x_4 + b_7 x_1 x_6 + b_7 x_2 x_5 + b_7 x_3 x_4\\
&\phantom{\,=b_0(c+1)} + b_7(1+c)x_1 x_2 x_4.
\end{aligned}
\end{equation}
Thus, the classification of the diagonal hierarchy~\cite{CGK17} gives
\begin{equation*}\label{e-exa-Wgate2}
D_\bb \in \begin{cases}
\mathcal{C}_4 \setminus \mathcal{C}_3, & \text{if } b_7 = 1, \\
\mathcal{C}_2 \setminus \mathcal{C}_1, & \text{if } b_7 = 0 \text{ and } (b_3, b_5, b_6) \neq 0, \\
\mathcal{C}_1, & \text{if } b_7 = b_3 = b_5 = b_6 = 0.
\end{cases}
\end{equation*}
Conjugating a general Pauli $X(\ba)Z(\bb), \,\ba,\bb\in \F_2^8$ then yields
\begin{equation*}
V = (WX(\ba)Z(\bb)W^\dagger)\ket{c,\bx} = (-1)^{f_\bb(c,\bx)} |c', x_1', \dots, x_7'\rangle,
\end{equation*}
where the transformed coordinates are given by $(c',\bx') = \s(\s(c,\bx)+\ba)$, that is,
\begin{equation}\label{e-x'}
\begin{aligned}
c' &= c+a_0,\,x_1' = x_1 + a_1,\, x_2' = x_2 + a_2,\, x_4' = x_4 + a_4, \\
x_3' &= x_3 + a_3 + a_1 x_2 + a_2 x_1 + a_1 a_2, \\
x_5' &= x_5 + a_5 + a_1 x_4 + a_4 x_1 + a_1 a_4, \\
x_6' &= x_6 + a_6 + a_2 x_4 + a_4 x_2 + a_2 a_4, \\
x_7' &= x_7 + a_7 + a_1 a_6 + a_2 a_5 + a_3 a_4 + a_1 x_6 + a_2 x_5 + a_4 x_3 + a_6 x_1 + a_5 x_2 + a_3 x_4 \\
 &\quad  + (c+a_0)(a_1 a_2 x_4 + a_1 a_4 x_2 + a_2 a_4 x_1 + a_1 a_2 a_4)\\
 &\quad + (1+c+a_0)(a_1 x_2 x_4 + a_2 x_1 x_4 + a_4 x_1 x_2)+a_0x_1x_2x_4.
\end{aligned}
\end{equation}
Note that~\eqref{e-exa-Wgate1} implies that $D_\bb = D_1D_2$, where $D_2\in \cC^{(2)}$ corresponding to the quadratic phases and $D_1\in \cC^{(4)}$ corresponding to the phase $b_7(1+c)x_1x_2x_4$.
On the other hand, the permutation $V_\ba:\ket{c,\bx}\mapsto \ket{c',\bx'}$ with $\bx'$ as in~\eqref{e-x'} is a product of the two permutations $V_1,\, V_2$ respectively given by
\begin{align*}
|c, \bx\rangle &\mapsto |c', x_1', x_2', \dots, x_6', x_7 + L_\ba\rangle\text{ and }
|c, \bx\rangle \mapsto |c, x_1, \dots, x_6, x_7 + H_\ba\rangle,
\end{align*}
where $L_\ba$ and $H_\ba$ denote the linear part and the higher-degree (non-linear) part in $x_7'-x_7$.
Note here that $V_1\in \cC^{(2)}$ since the basis permutation is affine. On the other hand $V_2$ is a controlled flip on the seventh qubit. This can be diagonalized by conjugation by Hadamard, that is, let $D_3 = H_7V_2H_7$. Since the phases are given by a degree 4 polynomial we have that $D_3\in \cC^{(4)}$.
Thus, $V= V_\ba D_\bb = V_1V_2D_1D_2 = V_1H_7D_3H_7D_1D_2 = V_1H_7D_3D_1H_7D_2$ where in the last equality we use $H_7D_1=D_1H_7$ since $D_1$ does not act on the seventh qubit.
Since $V_1H_7, H_7,D_2\in \cC^{(2)}$ and $D_3D_1\in \cC^{(4)}$, we have that
\[
W X(\ba) Z(\bb) W^\dagger \in \begin{cases}
\mathcal{C}_4 \setminus \mathcal{C}_3, & \text{if } (a_0,a_1, a_2, a_4, b_7) \neq 0, \\
\mathcal{C}_2 \setminus \mathcal{C}_1, & \text{if } a_0=a_1 = a_2 = a_4 = b_7 = 0 \text{ and } (a_3, a_5, a_6, b_3, b_5, b_6) \neq 0, \\
\mathcal{C}_1, & \text{if } a_0 = a_1 = a_2 = a_3 = a_4 = a_5 = a_6 = 0 \text{ and } b_3 = b_5 = b_6 = b_7 = 0.
\end{cases}
\]
\end{exa}
\subsection{On third level permutations}
Third level permutation gates were recently characterized in~\cite{HRT25}, where the authors show that, up to Clifford permutations, they are products of Toffoli gates in {\bf staircase} form.
A product of distinct Toffoli gates is said to be in staircase form if each gate $\Tof_{i,j,k}$ in the product satisfies $i < j < k$, and the target qubits appear in non-decreasing order with respect to the sequence in which the gates are applied.

We collect here a series of notions and results for third level permutations in staircase form from~\cite{HRT25} that we will use throughout.
\begin{lem}\label{L-helper0}
A permutation gate $U_\pi$ is in staircase form if and only if $\pi^{-1}_k(\bx) = x_k + \sum_{i<j<k}a_{i,j}x_ix_j$ for every $k$.
\end{lem}
\begin{lem}\label{L-helper}
Let $U_\pi\in \cC_n^{(3)}$ be a permutation in staircase form. Then
\begin{alphalist}
\item $\pi\ket{\bf0} = \ket{\bf0}$ and $\pi\ket{\be_i}=\ket{\be_i}$.
\item $\pi$ induces an algebra%
\footnote{The algebra can be defined in a more general setting using {\bf descending multiplication}~\cite[Definition~4.1]{HRT25}, but since we are only focusing on third level permutation gates in staircase form, we use this alternate simplified statement.}
structure on $\F_2^n$ where the multiplication $\be_i\cdot_\pi\be_j$ (for which we will simply write $\be_i\be_j$ when the context is clear) is defined via 
\begin{equation*}
\pi\ket{\be_i+\be_j} = \ket{\be_i+\be_j + \be_i\cdot_\pi\be_j}.
\end{equation*}
\item For all $\bx,\by\in \F_2^n$, we have
\begin{equation*}
\pi(\bx+\by) = \pi(\bx) + \pi(\by) + \pi(\bx)\cdot_\pi \pi(\by).
\end{equation*}
\item For $i<j$, we have $\be_i\be_j \in {\sf span}\{\be_k\mid k>j\}$.
\item $U_\pi^\dagger \in \cC^{(3)}$ if and only if $\deg(\pi_i)\leq 2$ if and only if $\be_i\be_j\be_k=0$ for all $i,j,k$.
\end{alphalist}
\end{lem}

The next result demonstrates that Example~\ref{exa-toff} is not a coincidence and further generalizes Lemma~\ref{L-U2}.
\begin{theo}\label{control-pi}
Let $U \in \mathcal{C}_n^{(3)} \setminus \mathcal{C}_n^{(2)}$ be a permutation gate in staircase such that $U$ and $U^\dagger$ differ exactly at one coordinate. Then
\[
\sfC(U) \in \begin{cases}
\mathcal{C}^{(5)} \setminus \mathcal{C}^{(4)}, & U^\dagger \in \mathcal{C}^{(3)}, \\
\mathcal{C}^{(6)} \setminus \mathcal{C}^{(5)}, & U^\dagger \notin \mathcal{C}^{(3)}.
\end{cases}
\]
\end{theo}
\begin{proof}
Let $\pi,\psi = \pi^{-1}$ be the permutations corresponding to $U, U^\dagger$ respectively, and let us assume $\pi_r\neq \psi_r$ for some unique $r$.
As seen before,
for $U\in \mathcal{C}_n^{(3)} \setminus \mathcal{C}_n^{(2)}$, we have $\sfC(U)(I \otimes P)\sfC(U)^\dagger \in \mathcal{C}^{(3)}$.
It remains to determine the exact level of $\sfC(U)(X \otimes P)\sfC(U)^\dagger$, which is determined by the gate $W = {\sf W}(U)$.
Let us first assume that $U^\dagger \in \mathcal{C}^{(3)}$. From~\cite[Lemma~2.13]{HRT25}, each $\pi_i,\psi_i$ has degree at most 2.
Now, for any $\bx \in \mathbb{F}_2^n$, by Lemma~\ref{L-helper}(a,c), we have
\begin{equation*}
\pi(\bx) = \bx + \sum_{i < j} x_i x_j \be_i \be_j.   
\end{equation*}
Since $\pi,\psi$ differ at the $r$th coordinate, there exists
$\bu \in \mathbb{F}_2^n$ such that $\pi(\bu) + \psi(\bu) = \be_r$. 
Since $\pi(\psi(\bu)) = \bu$, we obtain
\[
\be_r = \pi(u) + \bu + \psi(\bu) + u = \sum_{i < j} \big(\bu_i \bu_j + \psi_i(\bu) \psi_j(\bu)\big) \be_i \be_j.
\]
Multiplying $\be_r$ as above by any basis vector $\be_k$ gives $\be_r \be_k = 0$ due to Lemma~\ref{L-helper}(e). Thus, 
\[
\pi(\bx+\be_r)=\pi(\bx)+\pi(\be_r)+\pi(\bx)\pi(\be_r) = \pi(\bx) + \be_r.
\]
Hence, we can write the action of $U$ and $U^\dagger$ on $|x_r, \widehat{\bx}\rangle$ (where, with a slight abuse of notation, we write the $r$th qubit in front and use $\widehat{\bx}$ for the remaining qubits) as
\begin{equation}\label{U-action}
U|x_r, \widehat{\bx}\rangle = |x_r + t(\widehat{\bx}), \varphi(\widehat{\bx})\rangle, \text{ and } 
U^\dagger|x_r, \widehat{\bx}\rangle = |x_r + s(\widehat{\bx}), \varphi^{-1}(\widehat{\bx})\rangle.
\end{equation}
Note here that, from the assumption, we have $\varphi=\varphi^{-1}$, and moreover, $s(\widehat{\bx}) = t(\varphi(\widehat{\bx}))$.
Note also that $t,s,\varphi_i$ all have degree at most 2 due to Lemma~\ref{L-helper}(e).
On the other hand, $f(\widehat{\bx}):= t(\widehat{\bx})+s(\widehat{\bx})$ has degree exactly 2. 
Indeed, the degree cannot be 0 since otherwise $\pi=\psi$.
Additionally, by Lemma~\ref{L-helper}(a), it follows that $f({\bf 0}) = f(\be_i) = 0$, which implies that $f$ does not have linear (nor constant) terms.
Then, the action of $W$ is given by
\begin{equation*}
    W\ket{c,x_r,\widehat{\bx}} = \ket{c+1,x_r+t(\widehat{\bx})+cf(\widehat{\bx}),\varphi(\widehat{\bx})}.
\end{equation*}
Let us denote $\widehat{W} = H_rWH_r$, which lies in the same level as $W$. Let us also denote $\widehat{U} = H_rUH_r$.
We have
\begin{equation*}
    \widehat{W}\ket{c,x_r,\widehat{\bx}} = (-1)^{x_r(t(\widehat{\bx})+cf(\widehat{\bx}))}\ket{c+1,x_r,\varphi(\widehat{\bx})}.
\end{equation*}
For any $\ba\in \F_2^{n-1}$, since $\widehat{U}\in \cC^{(3)}$, we have 
\begin{equation*}
\widehat{U} (I\otimes X(\ba)) \widehat{U}^\dagger = (-1)^{x_r(s(\widehat{\bx}) + t(\varphi(\widehat{\bx})+\ba))}\ket{x_r,\varphi(\varphi(\widehat{\bx})+\ba)},
\end{equation*}
and thus, $\widehat{\bx}\mapsto \varphi(\varphi(\widehat{\bx})+\ba)$ is affine and $\deg(x_r(s(\widehat{\bx}) + t(\varphi(\widehat{\bx})+\ba))\leq 2$.
This implies $\deg(s(\widehat{\bx}) + t(\varphi(\widehat{\bx})+\ba))\leq 1$.
Similarly, considering the action of $\widehat{U}^\dagger$, we obtain $\deg(t(\widehat{\bx}) + s(\varphi(\widehat{\bx})+\ba))\leq 1$. Hence, $\deg(f(\widehat{\bx}) + f(\varphi(\widehat{\bx})+\ba))\leq 1$(we got this by adding left hand sides of above two bounds).
Let $P = X_c^\alpha Z_c^\gamma \otimes X_r^\beta Z_r^\eta\otimes X(\ba)Z(\bb)$.
Then $\widehat{W}P\widehat{W}^\dagger = A_PD_{\phi_P}$, where $A_P:\ket{c,x_r,\widehat{\bx}}\mapsto \ket{c+\a,x_r+\b,\varphi(\varphi(\widehat{\bx})+\ba)}$ is a Clifford gate, whereas $D_{\phi_P}:\ket{c,x_r,\widehat{\bx}}\mapsto (-1)^{\phi_P}\ket{c,x_r,\widehat{\bx}}$, with
\begin{align*}
\phi_P & = cx_r\Big(f(\widehat{\bx}) + f(\varphi(\widehat{\bx})+\ba) \Big) + x_r\Big(t(\widehat{\bx}) + t(\varphi(\widehat{\bx})+\ba) + (1+\a)f(\varphi(\widehat{\bx})+\ba) \Big)\\
& \quad + \b cf(\varphi(\widehat{\bx})+\ba) + \b\Big( t(\varphi(\widehat{\bx})+\ba)+(1+\a)(f(\varphi(\widehat{\bx}+\ba)\Big) + \g(c+1)+\eta x_r+\bb\varphi(\widehat{\bx}).
\end{align*}
It is straightforward to verify that $\deg(\phi_P)\leq 3$, and thus $\widehat{W}P\widehat{W}^\dagger\in \cC^{(3)}$.
Finally, for the exact order of the hierarchy, note that
\begin{equation}\label{exact-hierarchy}
WZ_rW^\dagger\ket{c,x_r,\widehat{\bx}} = (-1)^{x_r+t(\widehat{\bx})+cf(\widehat{\bx})}\ket{c,x_r,\widehat{\bx}},
\end{equation}
where $\deg(x_r+t(\widehat{\bx})+cf(\widehat{\bx})) = 3$, and hence $W\in \cC^{(4)}\setminus\cC^{(3)}$.

We now handle the case $U\in \cC^{(3)}$ but $U^\dagger \notin \cC^{(3)}$.
By assumption, we have $\deg(\psi_i)\leq 2$  for all $i$ and $\deg(\pi_i) \leq 2$ for $i\neq r$.
Let us denote $\cA$ the algebra $(\F_2^n,+,\cdot_\pi)$.
In this algebra, triple products correspond to cubic terms in $\pi$. Since these terms can only be in $\pi_r$, we have that $\cA^3\subseteq {\sf span}(\be_r)\subseteq \cA^3$ (since $\cA^3\neq 0$ due to Lemma~\ref{L-helper}(e)). 
By associativity, we have $\be_r\cA = \cA^4\subseteq \cA^3 = {\sf span}\{\be_r\}$.
By Lemma~\ref{L-helper}(d), we have that $\be_r\cA \subseteq {\sf span}\{\be_r\}\cap{\sf span}\{\be_k\mid k>r\} = \{0\}$.
This implies $\cA^4=0$ and hence $\deg(\pi) = 3$.
Now, we can write the action of $U$ and $U^\dagger$ on $|x_r, \widehat{\bx}\rangle$ as in~\eqref{U-action} with $\varphi=\varphi^{-1}$, $s(\widehat{\bx}) = t(\varphi(\widehat{\bx}))$, and  $s$ and $\varphi_i$ have degree at most 2 due to Lemma~\ref{L-helper}(e). However, in this case $t(\widehat{\bx})$ has degree 3 because $\deg(\pi)=3$. 
Consequently, $f(\widehat{\bx})= t(\widehat{\bx})+s(\widehat{\bx})$ has degree exactly 3 because the cubic terms of $t$ do not cancel against the quadratic polynomial $s$. Following the procedure in the case 1, since $\widehat{U}\in \cC^{(3)}$, for any $\ba \in \F_2^{n-1}$, we have that the conjugation $\widehat{U}(I \otimes X(\ba)) \widehat{U}^{\dagger}$ gives the same bound as in case 1; i.e, $\deg(s(\widehat{\bx}) + t(\varphi(\widehat{\bx})+\ba))\leq 1$. 
In particular, $\deg(t(\varphi(\widehat{\bx})+ \ba))=\deg(s(\widehat{\bx})+s(\widehat{\bx})+t(\varphi(\widehat{\bx})+ \ba))\leq 2$ (because $\deg(s(\widehat{\bx}))\leq 2$). 
Since $U^\dagger \notin \cC^{(3)}$, we cannot use the degree bound as in case 1 given by the conjugation $U^\dagger(I \otimes X(\widehat{\ba}))U$. 
Instead, because $\deg(s(\widehat{\bx}))\leq 2$, the polynomial $s(\widehat{\by})+s(\widehat{\by}+\widehat{\ba})$ is affine. Thus, substituting $\widehat{\by}=\varphi(\widehat{\bx})$, whose coordinates have degree at most $2$, we obtain $\deg(s(\varphi(\widehat{\bx}))+ s(\varphi(\widehat{\bx})+\widehat{\ba}))\leq2$. Using $s(\varphi(\widehat{\bx}))=t(\widehat{\bx})$, we get $\deg(t(\widehat{\bx})+s(\varphi(\widehat{\bx})+\widehat{\ba}))\leq2$. This implies, $\deg(f(\widehat{\bx}) + f(\varphi(\widehat{\bx})+\ba))\leq 2$. Consequently, $\deg(f(\varphi(\widehat{\bx})+\ba))=\deg(f(\widehat{\bx})+f(\widehat{\bx})+f(\varphi(\widehat{\bx})+\ba))\leq3$. Similarly, $\deg(t(\widehat{\bx})+t(\varphi(\widehat{\bx})+\ba))=\deg(f(\widehat{\bx})+s(\widehat{\bx})+t(\varphi(\widehat{\bx})+\ba))\leq3$. Now, it can be easily verified that $\deg(\phi_P)\leq4$, which implies that $\widehat{W}P\widehat{W}^\dagger\in \cC^{(4)}$. To conclude the exact hierarchy level, as in\eqref{exact-hierarchy} we have that $\deg(x_r+t(\widehat{\bx})+cf(\widehat{\bx})) = 4$, and hence $W\in \cC^{(5)}\setminus\cC^{(4)}$.
\end{proof}
For a permutation gate $U\in \cC^{(3)}$ in staircase form, with $\pi, \psi = \pi^{-1}$ the basis permutations corresponding to $U, U^\dagger$. Define 
$\d(\bx) = \pi(\bx)+\psi(\bx) = (\d_1(\bx),\ldots,\d_n(\bx))$ and let $S = \{j\mid \pi_j\neq \psi_j\} = \{j\mid \d_j\neq 0\}$. Let $d = {\sf max}_{j\in S}\deg(\d_j)$. 
We will consider the case $S\neq \emptyset$, as otherwise $U$ is Hermitian and that case has already been covered.
With this notation, we have the following two statements.
\begin{prop}
Let $U\in \mathcal{C}^{(3)}\setminus \mathcal{C}^{(2)}$ be a permutation gate in the staircase form.
If $\sfC(U) \in \mathcal{C}^{(4)} \setminus \mathcal{C}^{(3)}$. Then $U^2=I$.
\end{prop}
\begin{proof}
Let $W = {\sf W}(U) = \sfC(U)(X\otimes I)\sfC(U)^\dagger \in \cC^{(3)}\setminus\cC^{(2)}$. The action of $W$ is given by $\ket{c,\bx}\mapsto \ket{c+1,\pi(\bx)+c\d(\bx)}$. Thus,
\begin{equation}\label{e-Waction}
W(I\otimes Z_j)W^\dagger = \sum_{c,\bx}(-1)^{\pi_j(\bx)+c\d_j(\bx)}\ket{c,\bx}\bra{c,\bx}\in \cC^{(2)},
\end{equation}
and consequently ${\sf deg}(\pi_j+c\d_j)\leq 2$.
If $\d_j$ contains a monomial of degree at least two, multiplying it by $c$ would produce a monomial of degree at least three; this cannot cancel against $\pi_j$ because $\pi_j$ contains no control variable $c$. Thus, ${\sf deg}(\d_j) \leq 1$ and we may write $\d_j(\bx) = a_0+\sum_i a_ix_i$.
Now, by assumption (due to Lemma~\ref{L-helper}(a)), we have $\pi({\bf 0}) = {\bf 0}$ and $\pi(\be_i) = \be_i$.
The same is true for $\psi$ (as the inverse of $\pi$).
It follows that $\d_j({\bf 0}) = a_0$ and $\d_j(\be_i) = a_i$. Finally, $\pi_j = \psi_j$ for all $j$ and thus $U = U^\dagger$. This completes the proof.
\end{proof}
\begin{prop}
Let $U\in \mathcal{C}^{(3)}\setminus \mathcal{C}^{(2)}$ be a permutation gate in the staircase form.
If $\sfC(U) \in \mathcal{C}^{(\ell)}$ then $\ell \geq d+3$.
\end{prop}
\begin{proof}
As before, we only need to consider $W = {\sf W}(U)$, whose action on $I\otimes Z_j$ is given by~\eqref{e-Waction}.
If $j\notin S$, then $\d_j=0$, so this coordinate gives no useful information.
For $j\in S$, let $d_j = {\sf deg}(\d_j)$. Then ${\sf deg}(c\d_j) = d_j+1$.
By assumption (due to Lemma~\ref{L-helper}(e)), we have that ${\sf deg}(\psi_j)\leq 2$. Thus, ${\sf deg}(\pi_j+c\d_j)\leq d_j+1$.
It follows that $W(I\otimes \sfZ_j)W^\dagger\in \cC^{(d_j+1)}\setminus\cC^{(d_j)}$.
Finally, if $\sfC(U) \in \cC^{(\ell)}$, then $W(I\otimes Z_j)W^\dagger\in \cC^{(\ell-2)}$ and $\ell\geq d_j+3$ for all $j\in S$. The statement now follows.
\end{proof}
\subsubsection{Controlled staircase permutations}
Let $\mathbb{PU}(2^n) = \mathbb{U}(2^n)/\mathbb{U}(1)$ denote the projective unitary group where gates are understood up to phases. 
For $U \in \mathbb{U}(2^n)$, we will denote $\ov{U}$ its equivalence class in $ \mathbb{PU}(2^n)$.
Similarly, for a group/set $G\subseteq \mathbb{U}(2^n)$, we will denote $\ov{G} = \{\ov{U}\mid U\in G\}$.
We will make use of the {\bf centralizer} $\mathfrak{C}_G(S) = \{U\in G\mid UV = VU\text{ for all }V\in S\}$ and the {\bf center} $\mathfrak{Z}(G) = \mathfrak{C}_G(G)$.

The main goal of this subsection is to prove the following theorem.
As we will see, although the main targets are staircase permutations, we will prove a more general statement (that is, Theorem~\ref{control-triangularbooleanpermutation}).
\begin{theo}\label{T-control-staircase}
Let $U\in \cC_n^{(3)}\setminus \cC_n^{(2)}$ be a staircase permutation.
Then $\sfC(U)\in\cC_{n+1}^{(k)}$ with $k\leq 2^{n+2}-2$.
\end{theo}
First, we need some auxiliary results.
\begin{lem}\label{triangular-perm}
Let $T_n = \{\s:\F_2^n\rightarrow\F_2^n\mid \s_i(\bx) = x_i + f_i(x_1,\ldots,x_{i-1})\}$, where $f_i:\F_2^{i-1}\rightarrow\F_2$.
Then $T_n$ is a 2-group (that is, of size a power of 2) under composition.
\end{lem}
\begin{proof}
Note first that for $f_i = 0$ we obtain $\textbf{Id}\in T_n$.
Next, for $\pi, \tau \in T_n$ with $\pi_i(x) = x_i + f_i(x_1, \dots, x_{i-1})$ and $\tau_i(x) = x_i + g_i(x_1, \dots, x_{i-1})$, we have
\begin{align*}
(\pi \circ \tau)_i(\bx) &= \tau_i(\bx) + f_i(\tau_1(\bx), \dots, \tau_{i-1}(\bx)) \\
&= x_i + g_i(x_1, \dots, x_{i-1}) + f_i(\tau_1(\bx), \dots, \tau_{i-1}(\bx)).
\end{align*}
Since $\tau_j(\bx)$ depends only on $x_1,\ldots,x_{i-1}$ for $j<i$, we have that $\pi\circ\tau \in T_n$.
Finally, given $\by = \pi(\bx)$, the input $\bx$ can be obtained recursively as $x_1 = y_1+f_1, x_2=y_2+f_2(x_1),\ldots,x_i = y_i + f_i(x_1,\ldots,x_{i-1})$, which also gives $\pi^{-1}\in T_n$.
Moreover, observe that $f_i$ is an arbitrary Boolean function on $i-1$ variables, giving $2^{2^{i-1}}$ possible functions. These choices are independent and determine distinct triangular maps. Therefore,
\[
|T_n| = \prod_{i=1}^n 2^{2^{i-1}} = 2^{\sum_{i=1}^n 2^{i-1}} = 2^{2^n - 1}.
\]
Thus, $T_n$ is a $2$-group.
\end{proof}
\begin{lem}\label{signed-permutation}
Let \(G_n:= \left\{ U_{\pi,f} \mid \pi\in T_n,f:\mathbb F_2^n\to\mathbb F_2 \right\},\) where \(U_{\pi,f}|\bx\rangle=(-1)^{f(\bx)}|\pi(\bx)\rangle.\) Then $G_n$ is a group. 
Moreover, $\ov{G_n}$ has order $2^{2^{n+1}-2}$ and contains $\overline{\mathcal P_n}$.
\end{lem}
\begin{proof}
For $U_{\pi,f}, U_{\tau,g}\in G_n$, we have that 
\begin{equation*}
U_{\pi,f} U_{\tau,g}\ket{\bx} = (-1)^{g(\bx)}U_{\pi,f}\ket{\tau(\bx)} = (-1)^{g(\bx)+f(\tau(\bx))}\ket{\pi(\tau(\bx))}.
\end{equation*}
By Lemma~\ref{triangular-perm}, we have that $U_{\pi,f} U_{\tau,g}\in G_n$.
Additionally, the inverse of $U_{\pi,f}$ is given by 
\begin{equation*}
U_{\pi,f}^{-1}\ket{\bx} = (-1)^{f(\pi^{-1}(\bx))}\ket{\pi^{-1}(\bx)},
\end{equation*}
and thus $U_{\pi,f}^{-1}\in G_n$.

Finally, note that $|G_n| = |T_n|\cdot 2^{2^n} = 2^{2^{n+1}-1}$ and $|\ov{G_n}| = |G_n|/2 = 2^{2^{n+1}-2}$. The fact that $\ov{\cP_n}\subseteq \ov{G_n}$ is clear.
\end{proof}
\begin{rem}[Nilpotent group and nilpotency class]\label{R-nilpotent}
Here, for a group $G$, we will denote $[U,V] = UVU^{-1}V^{-1}$ the {\bf commutator} of $U,V$ and define $\mathfrak{Z}_{i+1}(G) = \{U\in G\mid [U,V]\in \mathfrak{Z}_i(G) \text{ for all } V\in G\}$.
The group $G$ is called {\bf nilpotent} if there exists $s$ such that $\mathfrak{Z}_s(G) = G$, and the smallest such $s$ is called the {\bf nilpotency class}.
We will use the fact that if $|G|=p^m$ for some prime $p$ and $m\geq 1$ then $G$ is nilpotent with nilpotency class $s\leq {\sf max}\{1,m-1\}$~\cite[Section~6.1, Proposition~2]{DummitFoote2004}.
\end{rem}
\begin{prop}\label{P-nilpotency}
Let $G\leq \mathbb{U}(2^n)$ be such that $\ov{\cP_n} \leq \ov{G}$.
If $\ov{G}$ has nilpotency class $s$ then $\mathfrak{Z}_j(\ov{G})\subseteq \ov{\cC^{(j)}}$ for all $j\geq 1$. 
In particular $\ov{G} \subseteq \ov{\cC^{(s)}}$.
\end{prop}
\begin{proof}
We will prove the statement by induction.
For $j = 1$, if $\ov U\in \mathfrak{Z}_1(\ov G)$, then $\ov U$ commutes with every element in $\ov G$, and thus in particular it commutes with every $\ov P\in \ov {\cP_n}$.
Thus $\mathfrak{Z}_1(\ov G)\subseteq \mathfrak{C}_{\mathbb{PU}(2^n)}(\ov{\cP_n})= \ov{\cP_n}$, and the statement is true for $j=1$.
Next, let $\ov U\in \mathfrak{Z}_j(\ov G)$, so that $[\ov U,\ov V]\in \mathfrak{Z}_{j-1}(\ov G)$ for every $\ov V\in \ov G$. In particular, this also holds for $\ov V\in \ov \cP_n$.
By the induction hypothesis, we have $[\ov U,\ov V]\in \ov{\cC^{(j-1)}}$.
Consequently, $\ov U\in \ov{\cC^{(j)}}$.
Finally, since $\ov{G}$ has nilpotency class $s$, we have that $\ov{G} = \mathfrak{Z}_s(\ov{G}) \subseteq \ov{\cC^{(s)}}$.
\end{proof}
\begin{theo}\label{control-triangularbooleanpermutation}
Let $\pi\in T_n$ and let $U_\pi$ be its corresponding permutation gate. 
Then $U_\pi\in \cC^{(k)}_n$ where $k\leq2^{n+1}-2$ and $\sfC(U_\pi)\in \cC^{(s)}_{n+1}$ where $s \leq 2^{n+2}-2$.
\end{theo}
\begin{proof}
Let $\pi\in T_n$.
The first statement follows directly from Lemma~\ref{signed-permutation} and Proposition~\ref{P-nilpotency}.
Next, we have that $\sfC(U_\pi)$ acts as
\begin{equation*}
\sfC(U_\pi)\ket{c,\bx} = \ket{c,x_1+cf_1,\ldots, x_n + cf_n(x_1,\ldots,x_{n-1})}.
\end{equation*}
Thus, as in Lemma~\ref{signed-permutation}, we have that $\sfC(U_\pi) \in G_{n+1}$.
Now, consider $H = \group{\cP_{n+1}, \sfC(U)}$, for which we have $\ov{\cP_{n+1}}\leq \ov{H}\leq \ov{G_{n+1}}$. 
Thus $\ov{H}$ is also a 2-group, and by Remark~\ref{R-nilpotent} its nilpotency class is $s\leq 2^{n+2}-2$.
The statement now follows by Proposition~\ref{P-nilpotency}.
\end{proof}
We now have all the pieces to prove Theorem~\ref{T-control-staircase}.\\

\noindent\textit{Proof of Theorem~\ref{T-control-staircase}}.
By assumption and by Lemma~\ref{L-helper0}, we have that $\pi^{-1}\in T_n$. 
Since $T_n$ is a group, we also have $\pi\in T_n$.
Now the result follows by Theorem~\ref{control-triangularbooleanpermutation}.
\section{Conclusions and future research}\label{Section6}
This paper has extended the framework of \textbf{Climbing the Clifford Hierarchy} by investigating successive square roots and controlled operations as mechanisms for constructing gates in higher levels of the Clifford hierarchy. For Hermitian Clifford gates, sufficient conditions and upper bounds for the hierarchy membership of successive square roots have been established using their symplectic representations. For Hermitian diagonal gates, an exact characterization has been obtained in terms of the integer-valued representation of their phase polynomials. In particular, the resulting hierarchy level need not increase by only one under successive square roots, revealing a richer structure than that observed for a single square-root operation. The interaction between successive square roots and controlled operations has also been investigated, yielding further constructions of gates in higher levels.

A second direction has concerned controlled third-level gates, particularly permutation gates in staircase form. The results provide conditions and bounds for their hierarchy membership, including constructions reaching the fifth and sixth levels. More generally, a group-theoretic approach based on finite 2-groups and nilpotency establishes that every triangular permutation $\pi\in T_n$, together with its controlled version, belongs to a finite level of the Clifford hierarchy. This establishes a connection between the algebraic structure of permutation groups and the Clifford hierarchy.

Several questions remain open. First, the general bounds obtained through nilpotency can be considerably larger than the actual hierarchy levels. Sharpening these bounds by exploiting the structure of triangular permutations, their Pauli periodicity, and the degrees of their coordinate polynomials is a natural direction for further investigation. In particular, determining the exact hierarchy levels of broader families of controlled staircase permutations remains of interest.

Second, the algebraic characterization of third-level staircase permutations through descending multiplications suggests the possibility of analogous characterizations at higher levels. For instance, fourth-level permutations may require algebraic structures involving both bilinear and higher-order operations, together with suitable compatibility identities. Establishing such a characterization, particularly within $T_n$, could provide a systematic approach to understanding permutation gates beyond the third level.

Finally, a more complete understanding of the interaction between successive square roots and controlled operations remains desirable, especially for non-diagonal gates. Identifying additional structural conditions that guarantee hierarchy membership, and determining when these operations yield exact increases in hierarchy level, may lead to more general constructions. Together, these questions point toward a broader algebraic theory of operations that climb the Clifford hierarchy.
\bibliography{biblio}

\begin{thebibliography}{10}

\bibitem{AG04stabilziersimulation}
Scott Aaronson and Daniel Gottesman.
\newblock Improved simulation of stabilizer circuits.
\newblock {\em Physical Review A}, 70(5):052328, 2004.
\newblock URL: \url{https://link.aps.org/doi/10.1103/PhysRevA.70.052328}, \href {https://doi.org/10.1103/PhysRevA.70.052328} {\path{doi:10.1103/PhysRevA.70.052328}}.

\bibitem{Aftab2026}
Junaid Aftab.
\newblock A cohomological characterization of the {Clifford} hierarchy, 2026.
\newblock URL: \url{https://arxiv.org/abs/2610.06699}.

\bibitem{Anderson2024}
Jonas~T. Anderson.
\newblock On groups in the qubit clifford hierarchy.
\newblock {\em Quantum}, 8:1370, Jun 2024.
\newblock \href {https://arxiv.org/abs/2212.05398} {\path{arXiv:2212.05398}}, \href {https://doi.org/10.22331/q-2024-06-13-1370} {\path{doi:10.22331/q-2024-06-13-1370}}.

\bibitem{anderson2026affine}
Jonas~T. Anderson, Andrew Connelly, and Mason Lovejoy-Johnson.
\newblock Affine equivalence in the clifford hierarchy.
\newblock {\em Quantum}, 10:2303, December 2026.
\newblock \href {https://arxiv.org/abs/2507.14370} {\path{arXiv:2507.14370}}, \href {https://doi.org/10.22331/q-2026-12-16-2303} {\path{doi:10.22331/q-2026-12-16-2303}}.

\bibitem{anderson2025controlledgatescliffordhierarchy}
Jonas~T. Anderson and Matthew Weippert.
\newblock Controlled {G}ates in the {C}lifford {H}ierarchy, 2025.
\newblock URL: \url{https://arxiv.org/abs/2410.04711}.

\bibitem{bastioni2026climbingcliffordhierarchy}
Luca Bastioni, Akash Bhople, Samuel Glandon, Tefjol Pllaha, Madison Stewart, and Phillip Waitkevich.
\newblock Climbing the {C}lifford {H}ierarchy.
\newblock {\em {Quantum}}, 10:2282, November 2026.
\newblock \href {https://doi.org/10.22331/q-2026-11-25-2282} {\path{doi:10.22331/q-2026-11-25-2282}}.

\bibitem{Beigi-qic10}
Salman Beigi and Peter~W. Shor.
\newblock {$\mathcal{C}_3$, Semi-{C}lifford and Generalized Semi-{C}lifford Operations}.
\newblock {\em Quantum Information and Computation}, 10:0041--0059, 2010.
\newblock URL: \url{http://arxiv.org/abs/0810.5108}.

\bibitem{CGK17}
Shawn~X. Cui, Daniel Gottesman, and Anirudh Krishna.
\newblock Diagonal gates in the {C}lifford hierarchy.
\newblock {\em Physical Review A}, 95(1):012329, 2017.
\newblock URL: \url{https://link.aps.org/doi/10.1103/PhysRevA.95.012329}, \href {https://doi.org/10.1103/PhysRevA.95.012329} {\path{doi:10.1103/PhysRevA.95.012329}}.

\bibitem{daley2022practical}
A.~J. Daley, I.~Bloch, C.~Kokail, S.~Flannigan, N.~Pearson, M.~Troyer, and P.~Zoller.
\newblock Practical quantum advantage in quantum simulation.
\newblock {\em Nature}, 607(7920):667--676, 2022.
\newblock URL: \url{https://doi.org/10.1038/s41586-022-04940-6}.

\bibitem{DeSilvaLautsch2026}
Nadish de~Silva and Oscar Lautsch.
\newblock The generalised semi-{Clifford} conjecture is false, 2026.
\newblock URL: \url{https://arxiv.org/abs/2609.11903}.

\bibitem{DummitFoote2004}
David~S. Dummit and Richard~M. Foote.
\newblock {\em Abstract Algebra}.
\newblock John Wiley \& Sons, Hoboken, NJ, 3rd edition, 2004.

\bibitem{Gottesman-nature99}
Daniel Gottesman and Isaac~L. Chuang.
\newblock Demonstrating the viability of universal quantum computation using teleportation and single-qubit operations.
\newblock {\em Nature}, 402(6760):390--393, 1999.
\newblock \href {https://doi.org/10.1038/46503} {\path{doi:10.1038/46503}}.

\bibitem{Grove2002}
Larry~C. Grove.
\newblock {\em Classical Groups and Geometric Algebra}, volume~39 of {\em Graduate Studies in Mathematics}.
\newblock American Mathematical Society, Providence, RI, 2002.
\newblock \href {https://doi.org/10.1090/gsm/039} {\path{doi:10.1090/gsm/039}}.

\bibitem{HRT25}
Zhiyang He, Luke Robitaille, and Xinyu Tan.
\newblock Characterization of permutation gates in the third level of the {Clifford} hierarchy.
\newblock In Rotem Arnon and Aram~W. Harrow, editors, {\em 21st Conference on the Theory of Quantum Computation, Communication and Cryptography (TQC 2026)}, volume 389 of {\em Leibniz International Proceedings in Informatics (LIPIcs)}, pages 2:1--2:17. Schloss Dagstuhl -- Leibniz-Zentrum f{\"u}r Informatik, 2026.
\newblock URL: \url{https://drops.dagstuhl.de/entities/document/10.4230/LIPIcs.TQC.2026.2}, \href {https://doi.org/10.4230/LIPIcs.TQC.2026.2} {\path{doi:10.4230/LIPIcs.TQC.2026.2}}.

\bibitem{HLCclimbing}
Jingzhen Hu, Qingzhong Liang, and Robert Calderbank.
\newblock Climbing the diagonal {C}lifford hierarchy.
\newblock {\em Academia Quantum}, 2(4), 2025.
\newblock URL: \url{https://doi.org/10.20935/AcadQuant7957}.

\bibitem{li2022paulihedral}
G.~Li, A.~Wu, Y.~Shi, A.~Javadi-Abhari, Y.~Ding, and Y.~Xie.
\newblock Paulihedral: a generalized block-wise compiler optimization framework for quantum simulation kernels.
\newblock In {\em Proceedings of the 27th ACM International Conference on Architectural Support for Programming Languages and Operating Systems}, pages 554--569, 2022.
\newblock URL: \url{https://arxiv.org/abs/2109.03371}.

\bibitem{MarcusSubramanianDallAgnol2026}
Maxwell Marcus, Sathyawageeswar Subramanian, and Marcel Dall'Agnol.
\newblock The generalized semi-{Clifford} conjecture holds at level 4, 2026.
\newblock URL: \url{https://arxiv.org/abs/2609.38751}.

\bibitem{OMeara}
O.~T. O'Meara.
\newblock {\em Symplectic groups}, volume~16 of {\em Mathematical Surveys}.
\newblock American Mathematical Society, Providence, R.I., 1978.

\bibitem{PRTC20}
Tefjol Pllaha, Narayanan Rengaswamy, Olav Tirkkonen, and Robert Calderbank.
\newblock Un-{W}eyl-ing the {C}lifford {H}ierarchy.
\newblock {\em {Quantum}}, 4:370, December 2020.
\newblock \href {https://doi.org/10.22331/q-2020-12-11-370} {\path{doi:10.22331/q-2020-12-11-370}}.

\bibitem{PVT21}
Tefjol Pllaha, Kalle Volanto, and Olav Tirkkonen.
\newblock Decomposition of {C}lifford {G}ates.
\newblock In {\em 2021 IEEE Global Communications Conference (GLOBECOM)}, pages 01--06, 2021.
\newblock \href {https://doi.org/10.1109/GLOBECOM46510.2021.9685501} {\path{doi:10.1109/GLOBECOM46510.2021.9685501}}.

\bibitem{QiSarkar2026}
Yifei Qi and Rahul Sarkar.
\newblock Semi-{Clifford}ness of the {Clifford} hierarchy for a single qudit in composite dimensions, 2026.
\newblock URL: \url{https://arxiv.org/abs/2610.06836}.

\bibitem{RCKP20}
Narayanan Rengaswamy, Robert Calderbank, Swanand Kadhe, and Henry~D. Pfister.
\newblock Logical {C}lifford {S}ynthesis for {S}tabilizer {C}odes.
\newblock {\em IEEE Transactions on Quantum Engineering}, 1:1--17, 2020.
\newblock \href {https://doi.org/10.1109/TQE.2020.3023419} {\path{doi:10.1109/TQE.2020.3023419}}.

\bibitem{suzuki1976generalized}
Masuo Suzuki.
\newblock Generalized {T}rotter's formula and systematic approximants of exponential operators and inner derivations with applications to many-body problems.
\newblock {\em Communications in Mathematical Physics}, 51(2):183--190, 1976.
\newblock \href {https://doi.org/10.1007/BF01609348} {\path{doi:10.1007/BF01609348}}.

\bibitem{trotter1959product}
Hale~F Trotter.
\newblock On the product of semi-groups of operators.
\newblock {\em Proceedings of the American Mathematical Society}, 10(4):545--551, 1959.
\newblock \href {https://doi.org/10.1090/S0002-9939-1959-0108732-6} {\path{doi:10.1090/S0002-9939-1959-0108732-6}}.

\bibitem{WangZhang2026}
Rongbiao~Thomas Wang and Bobby~Zixuan Zhang.
\newblock When is the {C}lifford hierarchy generalized semi-{C}lifford?, October 2026.
\newblock URL: \url{https://arxiv.org/abs/2610.06402}.

\bibitem{whitfield2011simulation}
J.~D. Whitfield, J.~Biamonte, and A.~Aspuru-Guzik.
\newblock Simulation of electronic structure {H}amiltonians using quantum computers.
\newblock {\em Molecular Physics}, 109(5):735--750, 2011.
\newblock URL: \url{https://arxiv.org/abs/1001.3855}.

\bibitem{xu2026controlledjumpcliffordhierarchy}
Yichen Xu and Xiao Wang.
\newblock Controlled jump in the {C}lifford hierarchy, 2026.
\newblock URL: \url{https://arxiv.org/abs/2602.22201}.

\bibitem{ZXI08}
Bei Zeng, Xie Chen, and Isaac~L. Chuang.
\newblock Semi-{C}lifford operations, structure of $\mathcal{C}_k$ hierarchy, and gate complexity for fault-tolerant quantum computation.
\newblock {\em Physical Review A}, 77(4):042313, 2008.
\newblock URL: \url{https://link.aps.org/doi/10.1103/PhysRevA.77.042313}, \href {https://doi.org/10.1103/PhysRevA.77.042313} {\path{doi:10.1103/PhysRevA.77.042313}}.

\end{thebibliography}
\bibliographystyle{plainurl}
\end{document}